\documentclass[11pt,a4paper]{article}

\usepackage[T1]{fontenc}
\usepackage[utf8]{inputenc}
\usepackage{amsmath}
\usepackage{newtxtext,newtxmath}
\usepackage[a4paper,margin=25mm]{geometry}
\usepackage{graphicx}
\usepackage{booktabs,tabularx,array,threeparttable}
\usepackage[table]{xcolor}
\usepackage{caption}
\usepackage{authblk}
\usepackage{titlesec}
\usepackage{placeins}
\usepackage{microtype}
\usepackage[super,sort&compress,numbers]{natbib}
\usepackage[colorlinks=true,allcolors=linkblue]{hyperref}
\hypersetup{pdftitle={Universal machine learning electron density with a field-conditioned equivariant reciprocal-space neural operator}}
\usepackage{xurl}

\definecolor{linkblue}{HTML}{1A4F8B}

\DeclareCaptionLabelSeparator{bar}{\ \textbar\ }
\graphicspath{{figures/}}

\titleformat{\section}{\large\bfseries}{}{0pt}{}
\titleformat{\subsection}{\normalsize\bfseries}{}{0pt}{}
\titleformat{\paragraph}[runin]{\normalsize\bfseries}{}{0pt}{}[.]
\titlespacing*{\section}{0pt}{2.2ex plus .4ex}{0.8ex}
\titlespacing*{\subsection}{0pt}{1.6ex plus .3ex}{0.4ex}
\titlespacing*{\paragraph}{0pt}{1.0ex plus .2ex}{0.6em}
\renewcommand{\figurename}{Fig.}

\makeatletter\renewcommand{\@biblabel}[1]{#1.}\makeatother

\newcommand{\pct}{\,\%}
\newcommand{\rz}{\rho_0}
\newcommand{\rhat}{\hat\rho}
\newcommand{\vF}{\mathbf{F}}
\newcommand{\vU}{\mathbf{U}}
\newcommand{\vG}{\mathbf{G}}
\newcommand{\vr}{\mathbf{r}}
\newcommand{\vR}{\mathbf{R}}
\newcommand{\vst}{\mathbf{v}}
\newcommand{\vu}{\mathbf{u}}
\newcommand{\vn}{\mathbf{n}}
\newcommand{\vL}{\mathbf{L}}
\newcommand{\va}{\mathbf{a}}
\newcommand{\Nb}{N_{\mathrm{b}}}
\newcommand{\CU}{C_U}
\newcommand{\Ueff}{U_{\mathrm{eff}}}
\newcommand{\Zval}{Z_{\mathrm{val}}}
\newcommand{\kmax}{k_{\mathrm{max}}}
\newcommand{\kU}{k_{U}}
\newcommand{\rc}{r_{\mathrm{cut}}}
\newcommand{\fc}{f_{\mathrm{cut}}}
\newcommand{\Nr}{N_{\mathrm{r}}}
\newcommand{\Ne}{N_{\mathrm{e}}}
\newcommand{\Kop}{\mathcal{K}}
\newcommand{\Norm}{\mathrm{Norm}}
\newcommand{\GELU}{\mathrm{GELU}}
\newcommand{\eA}{$e$\,\AA$^{-3}$}
\newcommand{\tn}[1]{\rlap{\textsuperscript{\,#1}}}

\title{\vspace{-8mm}\Large\bfseries Universal machine learning electron density with a field-conditioned
equivariant reciprocal-space neural operator}
\author{\normalsize Jeheon Woo\\
{\small Center for Artificial Intelligence and Natural Sciences, Korea Institute for Advanced Study,\\
Seoul 02455, Republic of Korea}\\
{\small\texttt{jhwoo1905@kias.re.kr}}}
\date{}

\begin{document}
\maketitle

\begin{abstract}
\noindent
A universal machine learning model of the electron density, the central quantity of density functional
theory, requires an accurate, fast and transferable architecture. Here we introduce
FERNO, a field-conditioned equivariant reciprocal-space neural operator. FERNO refines an initial density built
from the atomic structure, conditioning every layer on
a continuous atom field. Because its kernel depends only on the length of the wavevector, the operator is equivariant and applies to
any cell and resolution. Ablations show that each of these components contributes to its accuracy. Across extensive benchmarks of crystals and molecules, FERNO reduces
errors 1.8--9.5-fold relative to state-of-the-art models and is among the fastest. On metal--organic frameworks (MOFs), it extrapolates to cells far
larger than in training. Trained jointly on inorganic crystals, organic molecules and MOFs, the universal model FERNO-Uni covers 89 elements and, by few-shot fine-tuning,
matches published models on unseen systems with up to 240-fold fewer training structures.
\end{abstract}

The electron density is the central quantity of density functional theory (DFT), the most widely used quantum-mechanical method
for molecules and materials. The density shows how electrons are shared in bonds and transferred between
atoms\cite{hirshfeld1977,jorgensen2022equivariant}. In principle, it determines every ground-state property\cite{hohenberg1964}. In practice, DFT
calculations find it by iterating the Kohn--Sham equations to self-consistency\cite{kohn1965}, at a cost that grows cubically with the
system size. Machine learning models that predict the density directly from the atomic structure could provide accurate densities
without self-consistent iteration\cite{jorgensen2020deepdft,jorgensen2022equivariant,koker2024charge3net}. Properties
such as energies, forces and band structures then follow from solving the Kohn--Sham equations only
once\cite{koker2024charge3net,li2025superres,edengnn2026,woo2026transformer}.

Most published models fall into three groups. Probe models predict the density at individual points in space with a graph neural network
that passes messages from the neighboring atoms to each point\cite{jorgensen2020deepdft,jorgensen2022equivariant,koker2024charge3net}.
They are accurate but slow.
Basis models predict the coefficients of atom-centered or floating basis
functions\cite{fu2024scdp,elsborg2025electra,boa2026,elsborg2026electrafi}, which makes them fast but limits their
accuracy to what the basis can represent. Neural operators learn maps between continuous functions
in space and predict the density over the whole simulation cell at once\cite{kim2024gpwno}. A standard
Fourier neural operator (FNO)\cite{li2021fno}, however, learns a separate weight for each mode index (a different wavelength in every cell), so the operator is tied to the
cell it was trained on and is not equivariant under rotations. In electron density prediction, neural operators have so far
lagged behind the other two groups\cite{cheng2023infgcn,kim2024gpwno} and have received relatively little attention.

Existing models are also narrow in scope. Most are trained and tested within one data set, on molecules or on crystals. The first broader models have been trained across the Materials
Project\cite{koker2024charge3net,dpa3density2026,edengnn2026,eacnet2025} or across a large set of molecules\cite{pegolo2026petrho}. One recent neural operator was trained on both molecules and crystals, but it predicts the density from the Kohn--Sham potential in a
self-consistent cycle, not directly from the atomic structure\cite{khan2026ksfno}.
By contrast, universal machine learning interatomic potentials, trained once across the periodic
table\cite{chen2022m3gnet,deng2023chgnet,batatia2023mace} and, more recently, across molecules, materials and
catalysts\cite{wood2025uma}, have changed atomistic simulation. A universal electron density model needs an accurate and fast architecture that works for molecules,
dense crystals and porous frameworks, for cells of any size and on the grids of different calculations.

Here we introduce FERNO, a field-conditioned equivariant reciprocal-space neural operator
(Fig.~\ref{fig:overview}a). FERNO refines an initial density and conserves its electron number exactly. As in earlier
models\cite{lee2024deepscf,li2025superres,edengnn2026}, this initial density is a superposition of atomic densities. Fitted to the training
data, it is already 1.5 to 2.2 times more accurate on three benchmarks than the one from which a DFT calculation
starts\cite{jorgensen2022equivariant}. Every layer is conditioned on an atom field, a continuous function in space that represents the
atoms. Because its kernel depends only on the length of the physical wavevector\cite{efno2026}, the operator is equivariant and applies to any cell and
any grid spacing of the uniform mesh. Architectural ablations show that
each of these parts contributes to the accuracy.

To evaluate the architecture, we first train a separate FERNO model on each of fourteen benchmarks of inorganic crystals, organic molecules and
metal--organic frameworks (MOFs). On the thirteen with published values, from 19 other models in total, its error is 1.8 to 9.5
times lower than that of the best published model. FERNO is also among the fastest models, as timed on one of the crystal
benchmarks. Compared with the neural operator GPWNO\cite{kim2024gpwno}, it is 15 to 56 times more accurate and about 200
times faster. To test extrapolation in size, we build a benchmark of 18,398 MOFs\cite{rosen2021qmof} split by cell size. On cells beyond the training range, with up to 3.3 times as many atoms and 16 times the volume, FERNO has nearly the same mean error as within it. For one of these MOFs,
the predicted density supplies the electrostatic potential for a classical simulation of CO$_2$ adsorption, and the heat of adsorption
agrees with that from the DFT density.

Finally, we train one universal model, FERNO-Uni, jointly on inorganic crystals, organic molecules and MOFs
(Fig.~\ref{fig:overview}a). It accurately predicts the electron density of all three and covers 89 elements.
After few-shot fine-tuning, it matches published models on unseen systems with up to 240 times fewer training structures.

\section{Results}

\subsection{A neural operator for any cell and grid}

\begin{figure}[t!]
\centering
\includegraphics[width=\textwidth]{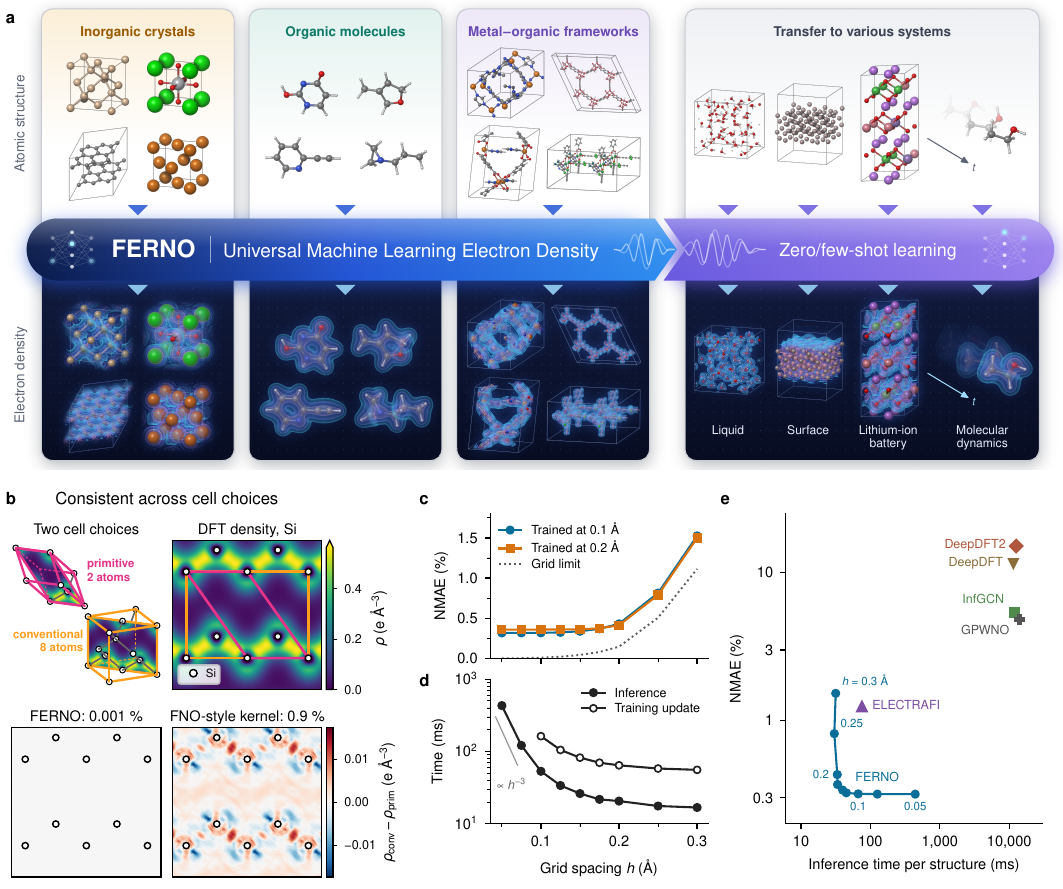}
\caption{\textbf{FERNO, a universal machine learning electron density model.}
\textbf{a}, One model maps the atomic structure to the electron density of inorganic crystals, organic molecules and
metal--organic frameworks, and transfers to other systems with few or no training structures. The densities shown are
from density functional theory (DFT).
\textbf{b}, Silicon in its primitive cell and in its conventional cell. Top, the two cells and the DFT density on the
(110) plane. Bottom, difference between the predictions in the two cells, for a smaller FERNO model and for the same model with a
mode-indexed (FNO-style) kernel (Methods). Percentages: absolute difference summed over the cell, relative to the summed prediction.
\textbf{c}, Normalized mean absolute error (NMAE) on the MP-Mixed test set against the grid spacing $h$ at which FERNO is run. Grid limit: error of
the DFT density after resampling to spacing $h$ and back.
\textbf{d}, Mean time per structure, without resampling to the grid of the DFT calculation, on one H200 GPU.
\textbf{e}, NMAE on the MP-Mixed test set against the mean time from the atomic structure to the density on the grid of the DFT calculation, on the same GPU.
Line: FERNO trained at 0.1~\AA, at the grid spacings of \textbf{c}; other markers: published models at their published errors.}
\label{fig:overview}

\end{figure}

FERNO maps an atomic structure (its lattice and the species and positions of its atoms) to the valence
electron density of the DFT calculation on a real-space grid of the cell (Fig.~\ref{fig:overview}a). The cell and the grid differ from one
calculation to the next, and even the same crystal can be described by different cells. FERNO is therefore designed so that the geometry enters
only through physical lengths, namely the lengths of the wavevectors and the distances between grid points and atoms. One set of weights then applies to
any cell and any grid. The same architecture and hyperparameters are used for inorganic crystals, organic molecules and MOFs; only the species, the use of a Hubbard-$U$ input, the
training grid and the length of training depend on the data set (Supplementary Table~1).

\begin{figure}[t!]
\centering
\includegraphics[width=\textwidth]{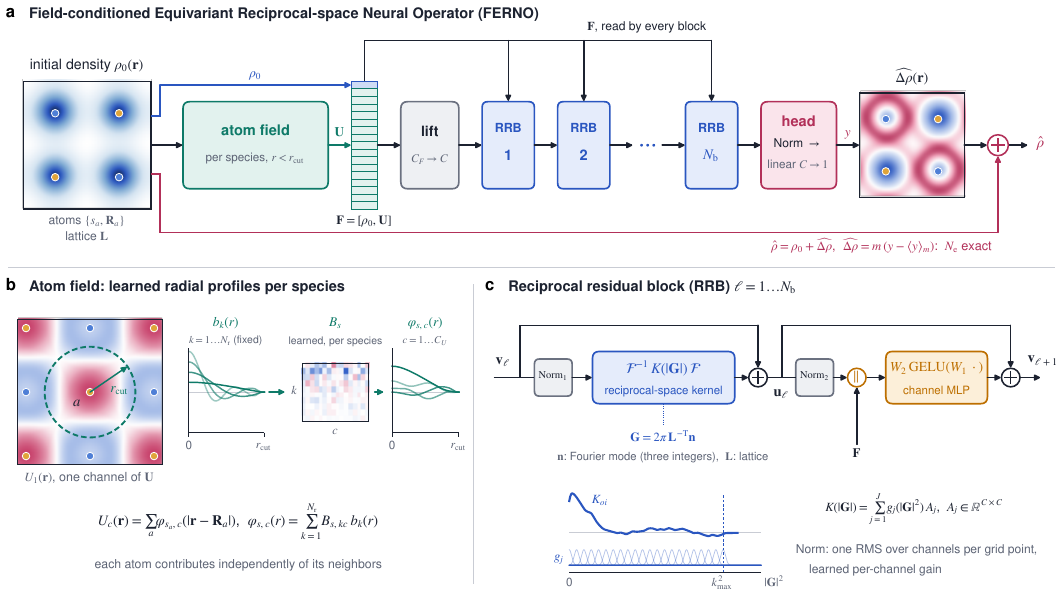}
\caption{\textbf{Architecture of FERNO.}
\textbf{a}, The initial density $\rz$ and the atom field $\vU$ form the input $\vF$ ($C_F$ channels), which is lifted to $C$ channels and
passed through $\Nb$ reciprocal residual blocks (RRBs). The head returns a field $y$, which gives the correction $\widehat{\Delta\rho}$ to $\rz$ and the prediction $\rhat$. $m$, smooth
mask of the support of $\rz$; $\langle y\rangle_m$, $m$-weighted mean of $y$; $\Ne$, electron number.
\textbf{b}, Atom field. The $\CU$ radial profiles $\varphi_{s,c}(r)$ of a species $s$ are learned combinations (table $B_s$) of
$\Nr$ Fourier--Bessel functions $b_k(r)$ inside the cutoff radius $\rc$; the field sums the profiles over the atoms and their periodic images.
\textbf{c}, Reciprocal residual block. The kernel multiplies the Fourier coefficients of the state $\vst_\ell$ by the
$C \times C$ matrix $K(|\vG|)$. A channel multilayer perceptron (MLP) then reads the state together with $\vF$. Bottom, each entry
$K_{oi}$ is a continuous function of $|\vG|^2$, a learned combination of $J$ Gaussians $g_j$ (dashed line: cutoff $\kmax^2$). The maps, profiles and curves are schematic.}
\label{fig:arch}

\end{figure}

FERNO has four parts (Fig.~\ref{fig:arch}a; Methods). (1) The initial density $\rz$ is a superposition of
spherical atomic densities fitted to the training densities. It carries the electron number and
most of the density, with a normalized mean absolute error (NMAE) of 3 to 10\pct{} across the fourteen benchmarks. (2) The atom field $\vU$ sums the learned radial profiles of the species over the atoms and their
periodic images (Fig.~\ref{fig:arch}b); the contribution of an atom is
spherical and does not depend on its neighbors. A species is an element together with the number of valence
electrons of its pseudopotential, so that one model can be trained on data sets whose pseudopotentials for an element
differ in this number. For data computed with DFT+$U$, the Hubbard parameter of each atom also enters through this field.
(3) The input $\vF = [\rz, \vU]$ is lifted pointwise to $C$ channels and passed through
$\Nb$ reciprocal residual blocks (RRBs; Fig.~\ref{fig:arch}c; $C = 96$ and $\Nb = 12$ in the main model). Each block
applies a reciprocal-space kernel and then a pointwise channel multilayer perceptron (MLP) that reads $\vF$
again, each after a normalization (Norm). (4) The head returns a correction to $\rz$ that is confined to the support of $\rz$ and sums to zero, so
the prediction conserves the electron number exactly.

To apply to any cell and to be equivariant under rotations, a kernel between scalar channels may depend on a Fourier mode
only through the length of its physical wavevector $\vG$, not through its index. The kernel is
therefore a matrix $K(|\vG|)$ whose entries are expanded in Gaussians of $|\vG|^2$ up to the plane-wave cutoff of the Materials
Project calculations (520~eV), as in Euclidean Fourier neural
operators\cite{efno2026}. The lattice enters a block only through $\vG$, and
the normalization acts on each grid point separately. FERNO is thus E(3)-equivariant under changes of the Cartesian frame and equivariant under
translations by a grid step (Methods).

The prediction is also nearly independent of the choice of cell. Figure~\ref{fig:overview}b shows that the predictions for silicon in the two-atom
primitive cell and in the eight-atom conventional cell differ by 0.001\pct{} of the density. With a kernel
that is a function of the Fourier mode index, as in an FNO (FNO-style kernel), they differ by 0.9\pct.

The operator is defined in the continuum, so a trained model runs at any grid spacing. We ran the model trained at a spacing $h = 0.1$~\AA{} on grids from 0.05 to 0.3~\AA{}
(Fig.~\ref{fig:overview}c). Its NMAE on the test set of MP-Mixed, a benchmark of Materials Project crystals, stays at 0.32\pct{} for
$h \le 0.125$~\AA{} and rises to 0.43\pct{} at 0.2~\AA, because a grid coarser than 0.13~\AA{} no longer
represents the whole density (Supplementary Note~1). Trained at
0.2~\AA, with one eighth of the grid points, the model still reaches 0.360\pct{} on grids of 0.1~\AA{} or finer.

A coarser grid makes inference and training faster (Fig.~\ref{fig:overview}d). At 0.1~\AA, FERNO needs 67~ms on one NVIDIA H200 GPU
from the atomic structure to the density on the grid of the DFT calculation. At 0.15~\AA, it needs 40~ms, and the error rises only from
0.319 to 0.338\pct{} (Fig.~\ref{fig:overview}e; Methods; model sizes: Supplementary Table~2).

\subsection{Benchmark accuracy and speed}

We trained one FERNO model on each of fourteen benchmarks and compared its test NMAE, on the full grid of
the DFT calculation, with those of 19 published models (eight in Table~\ref{tab:bench}, all in Supplementary Table~6). The benchmarks
(Extended Data Table~\ref{edtab:data}) cover inorganic crystals from the Materials Project\cite{jain2013mp,shen2022mpchg} with mixed PBE and PBE+$U$ calculations (MP-Mixed\cite{kim2024gpwno},
MP-Full\cite{koker2024charge3net}), cubic crystals (Cubic\cite{wang2022cubic}), organic molecules
(QM9\cite{ramakrishnan2014qm9,jorgensen2022data_qm9}), MOFs (QMOF\cite{rosen2021qmof,rosen2022qmof}), crystals from the ECD database (ECD-HSE06\cite{chen2025ecd}), molecular dynamics frames of ethylene carbonate
(EC\cite{jorgensen2022data_ec}), relaxed structures of a layered nickel--manganese--cobalt oxide cathode material
(NMC\cite{jorgensen2022data_nmc}) and molecular dynamics frames of six gas-phase molecules
(MD\cite{bogojeski2020,brockherde2017}; one benchmark per molecule).

\begin{table}[t!]
\caption{\textbf{Test error on fourteen benchmarks.} NMAE (\%) on the full grid of the DFT calculation, averaged over the
test set. Published values are from the cited papers, on the published split of the benchmark unless noted. FERNO: one model per
benchmark. FERNO-Uni: one model trained on MP-Full, QM9 and QMOF together. Bold: lowest value of the row; underlined: lowest
published value; ``--'': no published value.}
\label{tab:bench}
\centering
\fontsize{8.5}{10.5}\selectfont
\setlength{\tabcolsep}{2.8pt}
\begin{threeparttable}
\begin{tabular}{@{}l*{8}{r}@{\hspace{8pt}}r@{\hspace{5pt}}r@{}}
\toprule
Benchmark & DeepDFT2 & GPWNO\tn{a} & ChargE3Net & SCDP & ELECTRA & BOA & DPA3 & ELECTRAFI\tn{b} & FERNO &
FERNO-Uni\\
Ref. & \citenum{jorgensen2022equivariant} & \citenum{kim2024gpwno} & \citenum{koker2024charge3net} &
\citenum{fu2024scdp} & \citenum{elsborg2025electra} & \citenum{boa2026} & \citenum{dpa3density2026} &
\citenum{elsborg2026electrafi} & & \\
\midrule
MP-Mixed          & 15.11\tn{c} & 4.84 & --    & --    & --    & --    & --          & \underline{1.24}        & \textbf{0.319} & \\
MP-Full           & 0.799\tn{d} & --   & 0.523 & --    & --    & --    & \underline{0.436}\tn{e} & 0.58\tn{f}  & \textbf{0.242} & 0.247 \\
Cubic             & 10.37\tn{g} & 7.69 & --    & 2.59\tn{e} & --  & --    & --          & \underline{1.37}  & \textbf{0.291} & \\
QM9               & 0.27        & --\tn{h} & 0.196 & 0.178 & 0.176 & \underline{0.134} & 0.180\tn{e} & --      & \textbf{0.049} & 0.090 \\
QMOF              & --          & --   & --    & --    & --    & --    & --          & --          & \textbf{0.073} & 0.135 \\
ECD-HSE06         & --          & --   & 1.534\tn{i} & -- & --   & --    & --          & \underline{1.35}        & \textbf{0.524} & \\
EC                & \underline{0.18}        & --   & --    & --    & --    & --    & --          & --          & \textbf{0.029} & \\
NMC               & \underline{0.06}        & --   & \underline{0.060} & --    & --    & --    & \underline{0.060}       & --          & \textbf{0.033} & \\
MD: ethanol       & 8.83\tn{g}  & 4.00 & --    & 2.34  & 1.02  & \underline{0.710} & --          & --          & \textbf{0.104} & \\
MD: benzene       & 5.49\tn{g}  & 2.45 & --    & 1.13  & 0.45  & \underline{0.361} & --         & --          & \textbf{0.044} & \\
MD: phenol        & 7.00\tn{g}  & 2.68 & --    & 1.29  & \underline{0.56}  & \underline{0.56} & --          & --          & \textbf{0.062} & \\
MD: resorcinol    & 6.95\tn{g}  & 2.73 & --    & 1.35  & 0.62  & \underline{0.371} & --          & --          & \textbf{0.071} & \\
MD: ethane        & 6.36\tn{g}  & 3.67 & --    & 2.05  & 0.91  & \underline{0.772} & --         & --          & \textbf{0.081} & \\
MD: malonaldehyde & 10.68\tn{g} & 5.32 & --    & 2.71  & 0.80  & \underline{0.61} & --          & --          & \textbf{0.212} & \\
\bottomrule
\end{tabular}
\begin{tablenotes}[para,flushleft]
\footnotesize
\textsuperscript{a}Grid points with a positive DFT density only.
\textsuperscript{b}The model is given the electron number of the DFT density at test time.
\textsuperscript{c}Trained by the GPWNO authors with the official code.
\textsuperscript{d}Trained and scored by the ChargE3Net authors.
\textsuperscript{e}Not stated to be on the full grid.
\textsuperscript{f}On ELECTRAFI's own split of the same data.
\textsuperscript{g}Trained by the InfGCN authors\cite{cheng2023infgcn}.
\textsuperscript{h}Reported only on the last 1,600 test molecules (0.73).
\textsuperscript{i}Trained from scratch and scored by the authors of the ECD database\cite{chen2025ecd}.
\end{tablenotes}
\end{threeparttable}
\end{table}

FERNO has the lowest error on every benchmark with a published value, by factors of 1.8 (MP-Full, NMC) to 9.5
(MD: ethane) relative to the best published model (Table~\ref{tab:bench}).
On the eight benchmarks with a comparable value for the neural operator GPWNO, the error of FERNO is
15 (MP-Mixed) to 56 (MD: benzene) times lower.

We computed two derived properties, the electrostatic potential and the Hirshfeld
charges\cite{hirshfeld1977}, from the predicted and the DFT densities
(Extended Data Table~\ref{edtab:prop}; Methods). The root-mean-square error of the potential is 50~mV on MP-Full,
19~mV on QMOF and 2.2~mV on QM9 (initial density: 565--823~mV), and the mean absolute error of the charges is
at most 0.0033~$e$ (initial density: 0.064--0.079~$e$). FERNO is also more accurate than two published models for these properties. On 726 QM9
molecules outside the training sets of FERNO and BOA\cite{boa2026}, the errors of FERNO are about six
times lower than those of BOA, a wider margin than for the NMAE (2.7). On 500 MP-Full materials, they are two to
three times lower than those of ChargE3Net\cite{koker2024charge3net} (NMAE: 2.2).

On average, FERNO is faster than the five published models that we timed on MP-Mixed (Fig.~\ref{fig:overview}e).
ELECTRAFI\cite{elsborg2026electrafi}, the most accurate of them, needs 75~ms per structure and FERNO 67~ms.
DeepDFT, DeepDFT2, InfGCN and GPWNO\cite{jorgensen2020deepdft,jorgensen2022equivariant,cheng2023infgcn,kim2024gpwno} need 11 to 14~s,
about 200 times as long as FERNO. The run time of
FERNO scales with cell volume and that of ELECTRAFI with the number of atoms. ELECTRAFI is faster for cells of at most 15 atoms, and FERNO
for cells of more than 30 (Extended Data Fig.~\ref{ed:time}).

\subsection{Architectural ablation}

We removed or replaced one part of the architecture at a time and retrained a smaller version of the model (Table~\ref{tab:ablation}; $C = 64$, $\Nb = 8$). On MP-Mixed, the kernel has the largest effect. With
the FNO-style kernel, whose weights act at a different wavelength in every cell, the error rises by 89\pct. A head that predicts
the density directly instead of the correction to $\rz$ raises it by 26\pct, and removing the atom field raises it by
15\pct. With $\vF$ given to the lift only, the error rises by 3\pct. Without the Norm layers of the blocks, training
diverged; with a learned gate on each residual branch in their place,
the error is 47\pct{} higher.

We repeated four of the changes on the MD benchmark of ethanol (Table~\ref{tab:ablation}, last
columns). Three raise the error by 5--8\pct, but the direct head raises it by 195\pct, compared with
26\pct{} on MP-Mixed. A likely reason is that the density changes from frame to frame mostly because the
atoms move: $\rz$ follows them exactly, whereas the direct head has to learn this change. Each of the tested parts contributes to the accuracy, but
which one matters most depends on the data.

\begin{table}[t!]
\caption{\textbf{Ablation of the architecture.} Each row changes one part of a smaller version of FERNO ($C = 64$ channels, $\Nb = 8$ blocks), which is then
retrained. NMAE on the test set; change: relative to the first row, from unrounded values. Bold: lowest error of the column.}
\label{tab:ablation}
\centering
\fontsize{8.5}{10.5}\selectfont
\begin{threeparttable}
\setlength{\tabcolsep}{2.8pt}
\begin{tabular*}{\textwidth}{@{\extracolsep{\fill}}llrrrrr@{}}
\toprule
 & & \multicolumn{3}{c}{MP-Mixed} & \multicolumn{2}{c}{MD: ethanol} \\
\cmidrule(lr){3-5}\cmidrule(l){6-7}
Model & Modification & Parameters (M) & NMAE (\%) & Change & NMAE (\%) & Change \\
\midrule
FERNO (full)                & --                                                  & 2.418 & \textbf{0.366} & -- & \textbf{0.120} & -- \\
No atom field               & lift and blocks read $\rz$ only                      & 2.365 & 0.419 & $+15$\pct & 0.130 & $+8$\pct \\
Input field at the lift only & blocks do not read $\vF$                          & 2.383 & 0.378 & $+3$\pct & 0.127 & $+5$\pct \\
FNO-style kernel            & kernel depends on the mode index, not on $\vG$       & 2.418 & 0.692 & $+89$\pct & --\rlap{\textsuperscript{a}} & -- \\
Direct head                 & head predicts $\rho$, not the correction to $\rz$   & 2.418 & 0.459 & $+26$\pct & 0.355 & $+195$\pct \\
No block normalization\textsuperscript{b} & Norm layers replaced by learned scalar gates & 2.417 & 0.536 & $+47$\pct & 0.128 & $+6$\pct \\
\bottomrule
\end{tabular*}
\begin{tablenotes}[para,flushleft]
\footnotesize
\textsuperscript{a}Not run: all frames share one cell.
\textsuperscript{b}With neither Norm layers nor gates, the loss became very large or diverged.
\end{tablenotes}
\end{threeparttable}
\end{table}

\subsection{System-size extrapolation}

\begin{figure}[t!]
\centering
\includegraphics[width=\textwidth]{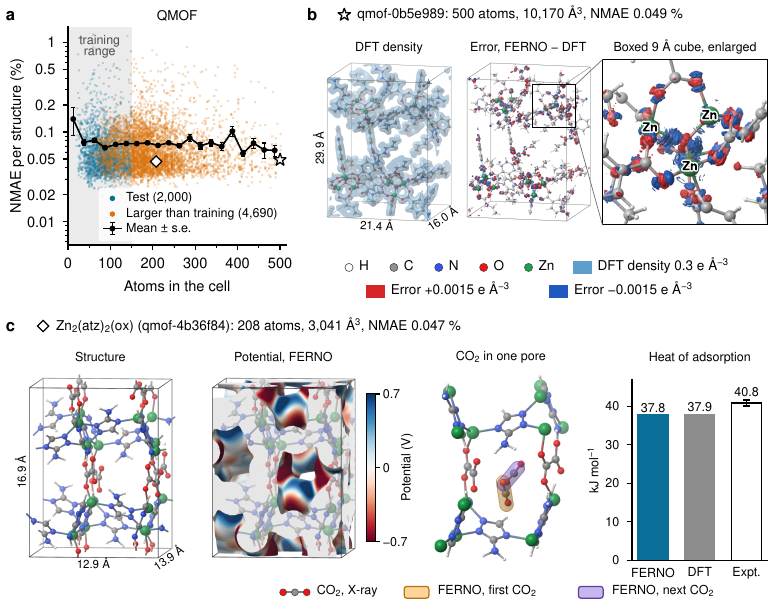}
\caption{\textbf{Cells larger than the training range.}
\textbf{a}, NMAE per structure against the number of atoms, for FERNO trained on QMOF cells of at most 150 atoms and
3,000~\AA$^3$. Orange: structures above at least one of the two limits. Black: mean $\pm$ standard error of all structures in bins of 25 atoms.
\textbf{b}, DFT density and error of the prediction for the cell marked by the star in \textbf{a}, with the cube around the
largest error enlarged.
\textbf{c}, Adsorption of CO$_2$ in the MOF marked by the diamond in \textbf{a} (atz, 3-amino-1,2,4-triazolate; ox, oxalate). From left to right: structure; electrostatic
potential from the predicted density on its isosurface at 0.0135~\eA, relative to the median on this surface (gray: framework, cut at the
faces of the cell); CO$_2$ in one pore; heat of adsorption at zero loading. CO$_2$ sites: from X-ray diffraction at 173~K\cite{vaidhyanathan2010co2}, and those of
strongest binding calculated with this potential and a classical force field, in the empty framework (first CO$_2$) and with the first site filled (next CO$_2$).
Heats: calculated at 298~K, and measured\cite{vaidhyanathan2010co2} (error bar: reported uncertainty).}
\label{fig:size}

\end{figure}

To test whether a model trained on small cells stays accurate on large ones, we built a benchmark of 18,398 MOFs from
the QMOF database, split by cell size (Methods). FERNO was trained on cells of at most 150 atoms and
3,000~\AA$^3$ and applied to the 4,690 structures that exceed at least one of the two limits, up to 500 atoms and
49,000~\AA$^3$, which are 3.3 and 16 times the limits (Fig.~\ref{fig:size}a). The error does not grow with the number of
atoms. The mean error is 0.075\pct{} on the larger cells and 0.073\pct{} on the 2,000 test structures within the training
range. It stays below 0.1\pct{} up to a cell volume of 20,000~\AA$^3$, about seven times
the training limit, and reaches 0.13\pct{} for the largest cells (Extended Data Fig.~\ref{ed:qmof}).
In a cell of 500 atoms, the largest errors lie close to the atoms (Fig.~\ref{fig:size}b). Larger cells allow longer-wavelength errors, to which the
electrostatic potential is sensitive, but its mean error rises only from 19~mV within the training range to 25~mV on the larger cells (Extended Data Fig.~\ref{ed:pore} and
Extended Data Table~\ref{edtab:prop}).

The predicted density can supply the electrostatic potential for molecular simulations, as the DFT density does\cite{watanabe2011potential}. As an example, we computed the adsorption of CO$_2$ in Zn$_2$(atz)$_2$(ox)
(atz, 3-amino-1,2,4-triazolate; ox, oxalate; 208 atoms), a MOF outside the training range, in which X-ray
diffraction has located CO$_2$ at two sites\cite{vaidhyanathan2010co2}. CO$_2$ interacts with the framework through a classical force field and the electrostatic
potential of the predicted density (Fig.~\ref{fig:size}c; Methods). The calculation finds both sites to within 0.4~\AA{} (C atoms): one is the strongest
site in the empty framework, and the other is the strongest once the first is filled. The heat of adsorption is 37.8~kJ~mol$^{-1}$,
compared with 37.9~kJ~mol$^{-1}$ from the DFT density and a measured value\cite{vaidhyanathan2010co2} of $40.8 \pm 0.8$~kJ~mol$^{-1}$. For the 390 test MOFs within the training range that have
sufficiently large pores, the heats from the predicted and DFT densities differ by 0.08~kJ~mol$^{-1}$ on average (initial density: 3.2~kJ~mol$^{-1}$; Supplementary Note~6).

\subsection{Universal machine learning electron density}

We trained one model, FERNO-Uni, on inorganic crystals (MP-Full), organic molecules (QM9) and MOFs (QMOF) together (240,821
structures with 89 elements as 105 species; Methods). On MP-Full, it nearly matches the model trained on that set alone (0.247\pct{} and 0.242\pct); on QM9 and
QMOF, its error is 1.8 to 1.9 times that of the single-set models. It remains more accurate than the best published
model on MP-Full and QM9 (Table~\ref{tab:bench}).

\begin{figure}[t!]
\centering
\includegraphics[width=\textwidth]{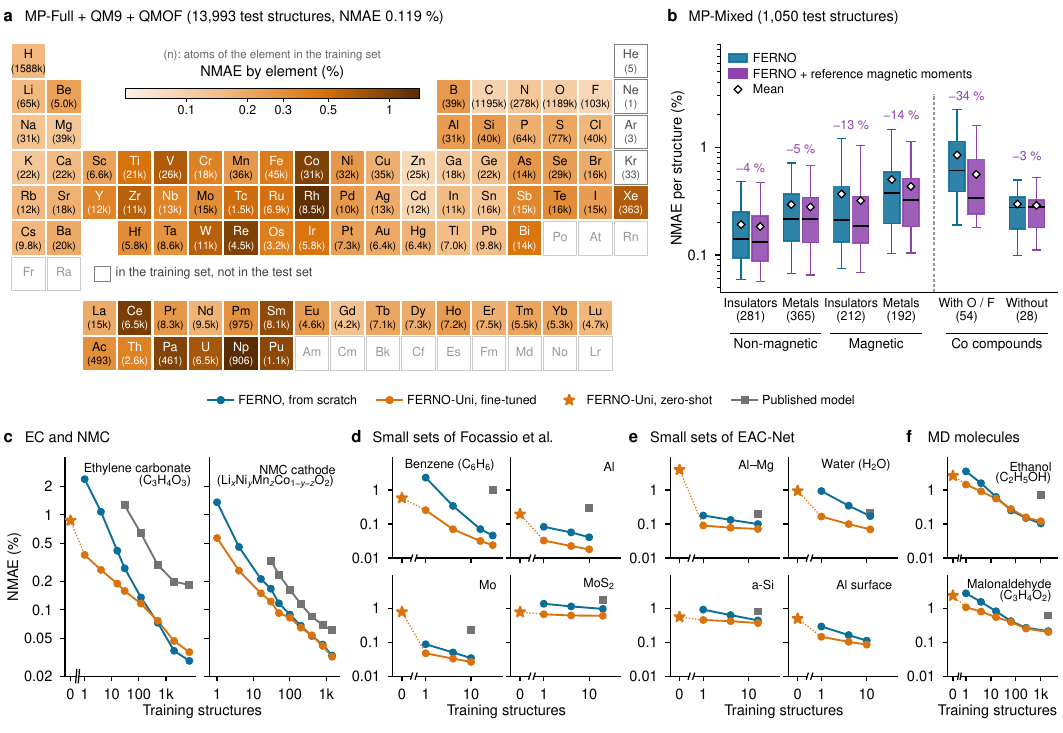}
\caption{\textbf{Error by element, by class and on unseen systems.}
\textbf{a}, NMAE by element for FERNO-Uni on the test sets of MP-Full, QM9 and QMOF, from a Hirshfeld partition of the error
(Methods). Gray symbols: elements not in the training set.
\textbf{b}, NMAE by class of structure on the MP-Mixed test set (numbers of structures in parentheses) for FERNO trained on
MP-Mixed, without and with the reference magnetic moments as an input. Boxes: quartiles and median; whiskers: 5th to 95th
percentile; percentages: change of the mean. The Co compounds are also part of the other four classes.
\textbf{c}--\textbf{f}, NMAE against the number of training structures for FERNO trained from scratch and for FERNO-Uni,
fine-tuned on the same structures or applied without further training (zero-shot; not possible for NMC). Published models: DeepDFT2\cite{jorgensen2022equivariant}
(\textbf{c}), those of refs.~\citenum{focassio2023} (\textbf{d}) and
\citenum{eacnet2025} (\textbf{e}; no value for the Al surface, upper bound for Al--Mg) and BOA\cite{boa2026} (\textbf{f}); in
\textbf{d}--\textbf{f}, trained on the full training set of each system. a-Si, amorphous silicon.}
\label{fig:error}

\end{figure}

To see how the error is distributed over the elements, we computed an NMAE for each element over the three test sets from a
Hirshfeld partition\cite{hirshfeld1977} of the error among the atoms (Fig.~\ref{fig:error}a; Methods). Among the 82 elements with at
least ten test atoms, the median is 0.23\pct{} and 69 lie below 0.5\pct. The error is 0.09--0.12\pct{} for C, N, O and F
and is highest for Np (1.40\pct; 11 test atoms), Rh (1.33\pct), Ce (1.06\pct) and Co (0.99\pct).

The error of Rh comes from six
MOFs (5.6\pct{} on their 24 Rh atoms, compared with 0.3\pct{} on the Rh atoms of MP-Full) and is due to a difference between the data sets. QMOF and MP-Full were computed with
different settings, which for Rh give different reference densities close to the nucleus (Supplementary Note~2). Rh is the same species in both sets,
and for Rh in the MOFs, the model predicts the density that it learned from MP-Full. The same holds to a lesser degree for Ce and a few other elements.

For Co, the error is highest in the oxides and fluorides of MP-Full, which were computed with a Hubbard $U$
(1.78\pct{} on their Co atoms, compared with 1.04\pct{} in the MOFs and 0.29\pct{} in the other MP-Full compounds). The Hubbard
$U$ alone does not explain this value: it is an input to the model, and the seven other elements with a Hubbard $U$ have errors of only 0.18\pct{} (Mn) to
0.70\pct{} (V) in such compounds.
The model trained on MP-Mixed alone shows the same contrast (Fig.~\ref{fig:error}b), with an NMAE per structure of 0.84\pct{} on the 54 Co
oxides and fluorides of its test set and 0.30\pct{} on the 28 other Co compounds.

Of these 54 oxides and fluorides, 52 are magnetic, and magnetic structures have higher errors in general.
For a magnetic material, DFT calculations can converge to different electronic states for the same atomic structure, and the reference is one
of them. In Co oxides and fluorides, these states can differ in the spin state of Co. To test whether this explains the higher error, we trained the MP-Mixed
model again with the magnitudes of the reference magnetic moments as an additional input. The error over the whole test set
falls from 0.319 to 0.289\pct. On the Co oxides and fluorides, it falls by 34\pct, compared with 3 to 8\pct{} on the other magnetic structures (Fig.~\ref{fig:error}b; Methods).
Part of the error for Rh and Co is due to missing information: the atomic structure specifies neither the calculation settings nor the spin state.

\subsection{Zero-shot and few-shot transfer to unseen systems}

We tested the transfer of FERNO-Uni to twelve systems (Fig.~\ref{fig:error}c--f). Four are benchmarks of Table~\ref{tab:bench}: EC, NMC and the MD molecules ethanol and malonaldehyde. The other eight have only
10--30 training structures each: benzene, Al, Mo and MoS$_2$\cite{focassio2023}, and an Al--Mg alloy, an Al surface,
liquid water and amorphous silicon\cite{eacnet2025}. None of these data were used to train FERNO-Uni,
but some of the same materials and molecules were, including the EC molecule (Methods). We applied FERNO-Uni without further training (zero-shot) and after fine-tuning on nested subsets of
each system's training structures (few-shot), and compared it with FERNO trained from scratch on the same subsets.

FERNO is data-efficient even when trained from scratch. With 120 structures of EC and 400 of NMC, it is more accurate
than DeepDFT2\cite{jorgensen2022equivariant} trained on 7,330 and 1,450 (Fig.~\ref{fig:error}c). On the eight
systems with 10--30 structures, its error with the full set is below the six published values and the one upper bound (Fig.~\ref{fig:error}d, e).

Without further training, FERNO-Uni can be applied to all twelve systems except NMC, whose Mn species is not in
the training sets. On eight of these eleven, its error is between 0.20\pct{} (Al) and
0.95\pct{} (water, computed with the SCAN functional); for benzene, Al,
MoS$_2$ and amorphous silicon, it is below that of the published model trained on the system. The error is higher on ethanol and malonaldehyde (2.3--2.6\pct), which were computed
with another DFT code and other pseudopotentials, and on the Al--Mg alloy (4.0\pct), whose reference density close to the Mg nuclei differs from that of the training sets, as for Rh.

Fine-tuning on a single structure lowers the error on all eleven systems, for example from 0.95 to 0.17\pct{} on water and, with the
atomic density of Mg refitted, from 4.0 to 0.09\pct{} on the Al--Mg alloy. With the same single structure, FERNO-Uni is more accurate on all
twelve systems than FERNO trained from scratch, by factors of 1.8 (Mo) to 9.1 (benzene). It reaches the error of DeepDFT2 on EC with 30 structures, 240 times fewer than DeepDFT2 (7,330; from
scratch: 120), and that of BOA\cite{boa2026} on ethanol and malonaldehyde with 16 (BOA: 1,002 and 2,000; from scratch: 16 and 64). The advantage over
training from scratch vanishes at a few hundred structures and reverses on the full sets of EC and ethanol.
FERNO-Uni is thus most useful where reference data are scarce.

\section{Discussion}

In electron density prediction, neural operators had been far less accurate than probe and basis models based on graph
neural networks. FERNO shows that a
neural operator can be both the most accurate model and among the fastest. We attribute
its accuracy to three design choices, each supported by the ablations (Table~\ref{tab:ablation}): learning only the
correction to an initial density, so that the model spends its capacity on bonding; a kernel that depends only on the length of the
physical wavevector; and an atom field that conditions every layer. None of these choices is specific to one kind of system, which is why one set of weights can serve
inorganic crystals, organic molecules and MOFs.

FERNO predicts only the total density, and its error is higher for magnetic materials,
where one structure can have several electronic states. Future work could add the magnetic state as an input and the spin
density as an output. FERNO-Uni is less accurate on molecules and MOFs than the single-set models; a larger model may close part of this gap, as the error on MP-Mixed falls with model size (Supplementary
Table~2). FERNO-Uni is universal in the kinds of systems that it covers, not in the level of theory. With fine-tuning,
however, a new system often needs only a few reference calculations, even with another functional or DFT code.

We did not use the predicted densities in DFT calculations. Earlier work has shown that such densities shorten self-consistent calculations
and give band structures from a single non-self-consistent
step\cite{koker2024charge3net,li2025superres,edengnn2026,woo2026transformer}; whether the lower errors reported here further improve such calculations remains to be tested,
especially for large cells, where DFT is most expensive and FERNO stays accurate.
We expect that the architecture can be extended to diverse tasks, such as
modeling charged systems and learning other field-to-field maps on periodic domains of any size and shape.

\section{Methods}

\subsection{Task, cell and grid}

Given a periodic structure with lattice $\vL = (\va_1, \va_2, \va_3)$ (the lattice vectors as columns) and atoms of
species $s_a$ at positions $\vR_a$, the model predicts the valence electron density $\rho(\vr)$ of the reference DFT calculation on a
real-space grid. For QM9, EC, NMC and the MD molecules, this is the stored grid of the DFT calculation (Supplementary Note~2). In all other sets, each structure is
converted to its Niggli-reduced cell\cite{krivy1976niggli}, and its density is resampled to a grid of spacing
$h = 0.1$~\AA{} by dropping the Fourier components that this grid does not represent. On the benchmarks, the
resampling causes an error below 0.01\pct{} on average (Supplementary Note~3 and Supplementary Table~3). The prediction is transferred back
to the stored cell and grid by zero padding in Fourier space and is scored there against the stored density.

\subsection{Architecture}

\paragraph{Initial density} The initial density is a superposition of spherical atomic densities,
\begin{equation}
\rz(\vr) = \sum_a \rho_{s_a}(|\vr - \vR_a|),
\end{equation}
where, here and below, sums and products over the atoms include their periodic images. The density $\rho_s$ of a species $s$ is a
non-negative combination of 36 Gaussian-type functions and one Slater-type function, multiplied by a smooth switch $S$ that falls from 1 to
0 between 3.4 and 4.0~\AA. It integrates to the number of valence electrons of the species. The coefficients are fitted to the
training densities by minimizing the NMAE of $\rz$ (Supplementary Note~4). On the test sets of QM9, EC and NMC, this NMAE is 9.2, 8.7 and 3.3\pct,
compared with 15, 13 and 7.1\pct{} reported for the density from which a DFT calculation starts\cite{jorgensen2022equivariant}. On the grid, $\rz$ is multiplied by a constant
close to one, so that it integrates exactly to the electron number $\Ne$, the sum of the numbers of valence electrons of the atoms.

\paragraph{Atom field} A species $s = (Z, \Zval)$ is an element together with the number of valence electrons of its
pseudopotential. Each species has $\CU$ learned radial profiles $\varphi_{s,c}$, and the field is their sum over the atoms,
\begin{equation}
U_c(\vr) = \sum_a \varphi_{s_a,c}(|\vr - \vR_a|), \qquad
\varphi_{s,c}(r) = \sum_{k=1}^{\Nr} B_{s,kc}\, b_k(r), \qquad
b_k(r) = \eta_k\, \fc(r)\, j_0\!\left(\frac{k\pi r}{\rc}\right).
\end{equation}
The $b_k$ are the Fourier--Bessel functions of a ball of radius $\rc$, with the spherical Bessel function $j_0$ of order zero, multiplied by a smooth
cutoff $\fc$ that falls from 1 to 0 over the last 0.3~\AA{} (Supplementary Note~4). The constant $\eta_k$ normalizes them to
$\int_0^{\rc} b_k^2\, r^2\, \mathrm{d}r = 1$, and all $k$ with $k\pi/\rc \le \kU$ are used. The table $B$, one $\Nr \times \CU$ matrix per species, is learned and
starts at zero. We use $\rc = 2.0$~\AA, $\kU = 16$~\AA$^{-1}$ ($\Nr = 10$) and $\CU = 16$.

\paragraph{$\Ueff$ input} For data computed with DFT+$U$, the matrix of atom $a$ becomes
$B_{s_a} + U_{\mathrm{eff},a}\, B'_{s_a}$, where $U_{\mathrm{eff},a}$ is the Hubbard parameter of the atom in the reference
calculation (in eV; zero without $+U$; Supplementary Table~4) and $B'$ is a second learned table that starts at zero. This
input is used for MP-Mixed, MP-Full, ECD-HSE06 and FERNO-Uni.

\paragraph{Reciprocal residual blocks} A pointwise linear lift maps the input $\vF = [\rz, \vU]$ ($C_F = 1 + \CU = 17$ channels; $\rz$ in \eA) to
the state $\vst_1$ with $C$ channels. Each of the $\Nb$ blocks, $\ell = 1, \ldots, \Nb$, then computes
\begin{equation}
\vu_\ell = \vst_\ell + \Kop\big[\Norm_1(\vst_\ell)\big], \qquad
\vst_{\ell+1} = \vu_\ell + W_2\, \GELU\big(W_1 [\Norm_2(\vu_\ell), \vF]\big)
\end{equation}
with its own kernel $\Kop$ and matrices $W_1$ and $W_2$. The second step is a channel multilayer perceptron (MLP) of hidden width $4C$ that reads
the normalized state concatenated with $\vF$ (GELU\cite{hendrycks2016gelu}; biases not shown). The columns of $W_1$ that read $\vF$ start at zero.

\paragraph{Reciprocal-space kernel} $\Kop$ multiplies the Fourier coefficients of its input $\mathbf{x}$ by a $C \times C$ matrix that
depends only on the length of the physical wavevector,
\begin{equation}
\widehat{\Kop[\mathbf{x}]}(\vG) = K(|\vG|)\, \hat{\mathbf{x}}(\vG), \qquad
K(|\vG|) = \sum_{j=1}^{J} A_j\, g_j(|\vG|^2), \qquad
g_j(q) = \exp\!\left[-\frac{(q - \mu_j)^2}{2\sigma^2}\right].
\end{equation}
Here $\vG = 2\pi \vL^{-\mathrm{T}} \vn$ is the wavevector of the Fourier mode $\vn \in \mathbb{Z}^3$, the $A_j$ are learned
$C \times C$ matrices, and the $J = 64$ centers $\mu_j$ are equally spaced from 0 to $\kmax^2$, with $\sigma = \kmax^2 / J$. This
parameterization follows ref.~\citenum{efno2026}. The limit $\kmax^2 = 136.5$~\AA$^{-2}$ corresponds to the
plane-wave cutoff of the Materials Project calculations, 520~eV; modes with $|\vG|^2 > \kmax^2 + 6\sigma$ and the Nyquist
planes are dropped. Because $K$ is real and depends only on $|\vG|$, $\Kop$ is a periodic convolution with a real radial kernel
that is the same function of distance in every cell (band limits: Supplementary Note~1).

\paragraph{Norm} Each Norm divides the $C$ channels at a grid point by their root mean square and multiplies every channel by a
learned gain. Its output at a point depends on that point only.

\paragraph{Output head and electron conservation} The head is a linear map of $\Norm(\vst_{\Nb+1})$ to one channel, initialized
to zero. Its output multiplied by $\lambda = 0.01$~\eA{} is the field $y$, and the prediction is
\begin{equation}
\rhat = \rz + m\,\big(y - \langle y\rangle_m\big), \qquad
\langle y\rangle_m = \frac{\sum_{\vr} m\, y}{\sum_{\vr} m}, \qquad
m(\vr) = 1 - \prod_a \big(1 - S(|\vr - \vR_a|)\big),
\end{equation}
where $m$ is a smooth mask of the support of $\rz$. Like $\rz$, the correction vanishes at points more than 4~\AA{} from every atom. It
sums to zero over the grid, so the prediction keeps the electron number of $\rz$ without rescaling. Non-negativity is not enforced.

\paragraph{Symmetry} The initial density, the atom field and the mask depend only on the distances between grid points and atoms, and the kernel only on
$|\vG|$. A rotation or reflection of the Cartesian frame also transforms the cell and its grid, so the values at the grid points do not change. A
shift of all atoms by one grid step shifts the output by the same step. The model is thus E(3)-equivariant under changes of
the frame and equivariant under translations by a grid step. We verified both to the rounding of 32-bit floating-point numbers on a model with
random weights. The mode-indexed kernel of an FNO\cite{li2021fno} is also unaffected by a rotation of the frame, because its modes turn with the cell. Its
output, however, depends on which lattice vectors describe the crystal, so even a rotation that maps the lattice onto itself
can change it; in this sense, an FNO is not equivariant. For FERNO, another choice of lattice vectors or a shift by a
fraction of a grid step changes only the grid points and the band limit, so the prediction changes only at the level of the discretization error
(Fig.~\ref{fig:overview}b, c).

\paragraph{Sizes} The main model has $C = 96$ and $\Nb = 12$, and the smaller model of Fig.~\ref{fig:overview}b and
Table~\ref{tab:ablation} has $C = 64$ and $\Nb = 8$ (8.05 and 2.40 million parameters without the species tables). They share
all other hyperparameters (Supplementary Table~5).

\subsection{Training}

The loss is the NMAE (see Evaluation) on the training grid, and each update uses one structure. The kernel matrices $A_j$ and the MLP
matrices $W_1$ and $W_2$ are trained with Muon\cite{jordan2024muon} and a decoupled weight decay of 0.01, and all other parameters
with Adam\cite{kingma2015adam}. The learning rate is 0.01 for both, with a linear warm-up over at most the first epoch and a
cosine decay to zero. All results use the exponential moving average of the weights (decay at most 0.999) after the last update; the
validation set is used for monitoring only. Training and inference run in 32-bit floating point with TensorFloat-32 matrix products,
which change the NMAE by less than 0.001\pct; the MP-Mixed models of Table~\ref{tab:ablation} were instead trained with bfloat16 mixed precision (see Ablation and cell-choice tests). Every model
was trained once; the numbers of epochs and updates are given in Supplementary Table~1. The model is implemented in
PyTorch\cite{paszke2019pytorch}, and structures are handled with pymatgen\cite{ong2013pymatgen}.

\paragraph{Universal model} FERNO-Uni is trained for 30 epochs on the union of the training sets of MP-Full, QM9 and QMOF
(240,821 structures, 105 species), in random order and without weighting of the sets, each set on the same grid as for its single-set
model. An update averages the gradients of three structures, one per GPU, and the learning rate is 0.03.

\subsection{Data sets and processing}

Extended Data Table~\ref{edtab:data} lists the data sets with their sources, splits and calculations. All densities are valence
densities of published calculations; none was recomputed for this work. Structures were excluded only where a file or record is missing or
defective and, in Cubic, where a pseudopotential could not be identified (Supplementary Note~2). This leaves 1,993 of the 2,000 test
structures of MP-Full and 986 of the 1,000 of Cubic.

The densities of MP-Mixed and MP-Full\cite{jain2013mp,shen2022mpchg} were computed by the Materials Project with
VASP\cite{kresse1996vasp}, projector augmented-wave (PAW) potentials\cite{blochl1994paw,kresse1999paw} and PBE\cite{perdew1996pbe} or
PBE+$U$\cite{dudarev1998}; we use the total density of these spin-polarized calculations. The density stored by VASP is the pseudo-density with the PAW
compensation charges and differs from the all-electron valence density close to the nuclei. Some of the calculations have been
replaced since ChargE3Net\cite{koker2024charge3net} was published, so the densities of some materials differ from those
on which it was trained and scored (Supplementary Note~2). The effect is small: on 500 of our test structures, its released model has an NMAE of 0.528\pct,
compared with the published 0.523\pct.

\paragraph{Species} Where a set has one pseudopotential per element, a species is simply the element. Cubic, ECD-HSE06 and the
combined training set of FERNO-Uni contain, for some elements, pseudopotentials with different numbers of valence electrons. There, the species is $(Z, \Zval)$, both in the initial density and in the atom field.

\paragraph{Size split of QMOF} The training (11,208), validation (500) and test (2,000) structures are drawn from the structures
of the QMOF database with at most 150 atoms and at most 3,000~\AA$^3$. Structures that share the reference code of the Cambridge
Structural Database, the MOFid key or the reduced formula are kept in the same part. The 4,690 larger structures are used for testing
only; 360 of them share one of these identifiers with a smaller structure (Supplementary Note~2), and without them, the mean error on the larger cells is
0.076\pct{} instead of 0.075\pct.

\subsection{Evaluation}

\paragraph{Metric and published values} The reported error is the normalized mean absolute error
\begin{equation}
\mathrm{NMAE} = \frac{\sum_{\vr} |\rhat(\vr) - \rho(\vr)|}{\sum_{\vr} \rho(\vr)}
\end{equation}
on the full stored grid of a structure, averaged over the test structures and given in percent. The published values of
Table~\ref{tab:bench} are those of the cited papers, on the same split unless a note of the table or Supplementary Note~5 says otherwise. We did not
retrain published models. Supplementary Note~5 and Supplementary Table~6 give the values of all 19 models and explain how the definitions of
the papers differ.

\paragraph{Timing} All times are per structure on one NVIDIA H200 GPU. The times of Fig.~\ref{fig:overview}e, Extended Data
Fig.~\ref{ed:time} and Supplementary Table~2 run from the atomic structure to the density on the grid of the DFT calculation, for
the 1,050 test structures of MP-Mixed. The times of Fig.~\ref{fig:overview}d do not include the resampling to that grid and are averages over
100 of these structures. ELECTRAFI is timed with its released code and weights. DeepDFT, DeepDFT2, InfGCN and GPWNO are timed with the code
and settings of the GPWNO repository\cite{kim2024gpwno} and untrained weights, because no weights are released for this
benchmark; the time does not depend on them. Details are in Supplementary Note~5.

\paragraph{Derived properties} Each property is computed with the same code from the predicted and the DFT valence densities,
and the error is the difference between the two results. The Hartree potential $v_{\mathrm{H}}$ (the energy of an electron in the electrostatic potential of the electrons)
and the Hartree energy of a density with Fourier coefficients $\rho_{\vG}$ are
\begin{equation}
v_{\mathrm{H}}(\vG) = 4\pi\kappa\, \frac{\rho_{\vG}}{|\vG|^2}, \qquad
E_\mathrm{H}[\rho] = 2\pi \kappa V \sum_{\vG \neq 0} \frac{|\rho_{\vG}|^2}{|\vG|^2},
\end{equation}
where $v_{\mathrm{H}}(0) = 0$, $V$ is the cell volume and $\kappa = e^2/4\pi\varepsilon_0$. The ions contribute the same to both results, so the error of the
electrostatic potential is that of $-v_{\mathrm{H}}/e$. We report the root-mean-square error of the
potential over the grid and, per atom, the absolute error of the Hartree energy and the self-energy
$E_\mathrm{H}[\rhat - \rho]$ of the density error. The Hirshfeld charge of an atom is
$\Zval - \int w_a\, \rho\, \mathrm{d}\vr$, with weights $w_a$ as in equation~(\ref{eq:hirshfeld}), but computed from the valence densities of free neutral
atoms\cite{mortensen2024gpaw}. The dipole moment of a QM9 molecule is that of the density in one cell. The published models are
run with their released weights, ChargE3Net on 500 materials drawn at random from the MP-Full test set and BOA on the 726 QM9
molecules that are test molecules of both FERNO and BOA (Supplementary Notes~2 and~6).

\paragraph{CO$_2$ adsorption} The framework is rigid, in the geometry of the QMOF database. It acts on CO$_2$ through
Lennard-Jones terms and through the electrostatic potential of its ions and valence density. The Lennard-Jones parameters are those of the universal force field (UFF)\cite{rappe1992uff} for the framework and
of the transferable potentials for phase equilibria (TraPPE)\cite{potoff2001trappe} for CO$_2$ (Lorentz--Berthelot mixing rules, truncated at 12.8~\AA). The electrostatic potential
acts on the point charges of TraPPE CO$_2$, so the framework atoms need no partial charges, as in ref.~\citenum{watanabe2011potential}. The heat of adsorption at zero loading is
\begin{equation}
Q_{\mathrm{st}} = k_\mathrm{B}T - \frac{\big\langle E_\mathrm{int}\, \mathrm{e}^{-E_\mathrm{int}/k_\mathrm{B}T} \big\rangle}
{\big\langle \mathrm{e}^{-E_\mathrm{int}/k_\mathrm{B}T} \big\rangle},
\end{equation}
where $E_\mathrm{int}$ is the interaction energy of one molecule with the framework, $T = 298$~K, and the averages run over random
positions and orientations of the molecule (Widom insertion\cite{widom1963}). The same ones are used for all densities, $4 \times 10^7$ for Fig.~\ref{fig:size}c (standard error 0.05~kJ~mol$^{-1}$) and $10^6$ for each of the 390 test
structures whose pores hold a sphere of 2~\AA{} radius. The calculated sites of Fig.~\ref{fig:size}c are minima of
$E_\mathrm{int}$; for the next molecule, the eight equivalent sites of the first molecule in the cell are filled.

We chose Zn$_2$(atz)$_2$(ox) (qmof-4b36f84) because both the sites and the heat of adsorption of CO$_2$ have been measured
and because a classical force field describes them, as simulations in the original study had shown\cite{vaidhyanathan2010co2}. The
heats calculated with the predicted and with the DFT density both lie about 3~kJ~mol$^{-1}$ below the measured one, so this deviation
does not come from the error of the predicted density. Details and checks are in Supplementary Note~6.

\subsection{Ablation and cell-choice tests}

\paragraph{Ablation models} The models of Table~\ref{tab:ablation} on MP-Mixed were trained for 50 epochs at $h = 0.15$~\AA{} (Supplementary Note~1) with bfloat16
mixed precision and without the $\Ueff$ input, and were scored at $h = 0.1$~\AA. Those on ethanol were trained with the settings of FERNO on that benchmark. The effect of the seed is small: with three seeds, the validation errors of an earlier
version of the model, trained on 2,000 structures of MP-Mixed, lay within 1.4\pct{} of
each other.

In the FNO-style kernel, $\vG$ is replaced by $2\pi\vn / L_0$ with one fixed length $L_0 = 6.57$~\AA{} for all structures, so
the kernel is the same function of the mode index $\vn$ in every cell, as in an FNO\cite{li2021fno}. It keeps the radial form of FERNO and, unlike an FNO, has no free
weight per mode. The direct head is a linear readout of the last state without Norm, made non-negative by a ReLU and rescaled to
the electron number; $\rz$ remains an input. Without block normalization, training was unstable at the learning rate of the other models, so the two Norm layers of
each block are replaced by a learned scalar gate on each residual branch, initialized at zero
(ReZero\cite{bachlechner2021rezero}); the head keeps its Norm.

\paragraph{Cell-choice test} The maps of Fig.~\ref{fig:overview}b are from the full model and the FNO-style model of
Table~\ref{tab:ablation}. Silicon (mp-149) is not in any MP-Mixed split. Both cells are predicted on a $110^3$ grid (spacing at most 0.05~\AA), so
every grid point of the conventional cell is also a grid point of the primitive cell and no interpolation is needed. The percentages are
relative to the summed prediction in the primitive cell.

\subsection{Error analysis}

\paragraph{Error by element} The error of FERNO-Uni on the test sets of MP-Full, QM9 and QMOF is partitioned among the atoms with Hirshfeld
weights\cite{hirshfeld1977} computed from the atomic densities of $\rz$, periodic images included. The NMAE of an element $X$ is
\begin{equation}
\frac{\sum_{a \in X} \int w_a\, |\rhat - \rho|\, \mathrm{d}\vr}{\sum_{a \in X} \int w_a\, \rho\, \mathrm{d}\vr}, \qquad
w_a(\vr) = \frac{\rho_{s_a}(|\vr - \vR_a|)}{\sum_{a'} \rho_{s_{a'}}(|\vr - \vR_{a'}|)},
\label{eq:hirshfeld}
\end{equation}
where $a \in X$ runs over all atoms of the element in the three test sets. Grid points outside the range of every atomic
density are assigned to the nearest atom. Because the weights overlap, an error in a bond is shared by both atoms, so the
value shows where the error lies rather than which element causes it.

\paragraph{Classes of structures and reference magnetic moments} A structure of Fig.~\ref{fig:error}b is magnetic if the largest
atomic magnetic moment in its Materials Project calculation exceeds 0.5~$\mu_\mathrm{B}$, and a metal if the Materials Project labels it as one, otherwise an insulator. The
last two classes contain the structures with Co, with and without O or F. For the second box of each class, the main model is
trained from scratch on MP-Mixed with the magnitude of the reference magnetic moment of each atom as an additional input, which
enters the atom field in the same way as $\Ueff$. Without the Co oxides and fluorides, this input lowers the error by 4\pct{} for the non-magnetic insulators, 5\pct{} for the non-magnetic metals,
3\pct{} for the magnetic insulators and 8\pct{} for the magnetic metals.

\subsection{Zero-shot and few-shot tests}

The training sets of FERNO-Uni contain none of the data of the twelve systems of Fig.~\ref{fig:error}c--f, but they do contain some of the same materials and
molecules, among them face-centered cubic Al, body-centered cubic Mo, 2H-MoS$_2$ and the isolated molecules of water, ethanol and ethylene carbonate
(Supplementary Note~2).

\paragraph{Subsets} The training structures of a system are shuffled once, and the subset of $n$ structures consists of the first $n$ in
this order, so the subsets are nested. The sizes are 1, 4, 16, 64 and 256, as far as the system has that many structures, and the
full set. For EC and NMC, the sizes above 16 are those of the reduced training sets published with
DeepDFT2\cite{jorgensen2022equivariant}; MoS$_2$ has no subset of 16 (Supplementary Note~2). All models are scored on the full test set of the system. The sources of the published values of Fig.~\ref{fig:error}c--f are given in Supplementary Note~5.

\paragraph{Training from scratch} FERNO is trained on each subset with the settings of the main models, and the initial density
is fitted to the subset alone. The number of epochs is 300 for $n < 100$, 100 for $n$ up to 2,000 and 50 above.

\paragraph{Zero-shot} FERNO-Uni is applied as trained, with its own initial density and a zero $\Ueff$ input. It cannot be applied
to NMC, whose Mn species (seven valence electrons) is not in the training sets.

\paragraph{Fine-tuning} All weights of FERNO-Uni are trained further, for the same numbers of epochs as from scratch, at a learning rate of
0.001 for $n < 100$ and 0.01 for larger $n$; the rates were chosen on structures outside the test sets. The initial density keeps
the atomic densities of FERNO-Uni except for two species, which are fitted to the subset: the Mn of NMC, which is new to the model,
and the Mg of the Al--Mg alloy, whose stored densities near the nucleus differ from those of the training sets (Supplementary
Note~2).

\subsection{Data availability}

All data sets are public: the Materials Project electron densities\cite{jain2013mp,shen2022mpchg}, the cubic
set\cite{wang2022cubic}, the QM9, EC and NMC
densities\cite{jorgensen2022data_qm9,jorgensen2022data_ec,jorgensen2022data_nmc}, the QMOF
database\cite{rosen2021qmof,rosen2022qmof}, the ECD database\cite{chen2025ecd}, the MD
molecules\cite{bogojeski2020,brockherde2017} and the small sets of Focassio et al.\cite{focassio2023} and EAC-Net\cite{eacnet2025}. The X-ray structures of Zn$_2$(atz)$_2$(ox) with
CO$_2$\cite{vaidhyanathan2010co2} are available from the Cambridge Crystallographic Data Centre (CCDC 782638--782642). The lists of
structures of every split, including the size split of QMOF, the identifiers of the Materials Project calculations and the Source Data of the figures
will be made publicly available upon publication.

\subsection{Code availability}

The code of FERNO, the scripts that produce the figures and tables and the trained weights of every model of
Table~\ref{tab:bench}
will be made publicly available upon publication.

\FloatBarrier
\bibliographystyle{naturemag}
\bibliography{references}

\begin{thebibliography}{10}
\expandafter\ifx\csname url\endcsname\relax
  \def\url#1{\texttt{#1}}\fi
\expandafter\ifx\csname urlprefix\endcsname\relax\def\urlprefix{URL }\fi
\providecommand{\bibinfo}[2]{#2}
\providecommand{\eprint}[2][]{\url{#2}}

\bibitem{hirshfeld1977}
\bibinfo{author}{Hirshfeld, F.~L.}
\newblock \bibinfo{title}{Bonded-atom fragments for describing molecular charge densities}.
\newblock \emph{\bibinfo{journal}{Theor. Chim. Acta}} \textbf{\bibinfo{volume}{44}}, \bibinfo{pages}{129--138} (\bibinfo{year}{1977}).

\bibitem{jorgensen2022equivariant}
\bibinfo{author}{J{\o}rgensen, P.~B.} \& \bibinfo{author}{Bhowmik, A.}
\newblock \bibinfo{title}{Equivariant graph neural networks for fast electron density estimation of molecules, liquids, and solids}.
\newblock \emph{\bibinfo{journal}{npj Comput. Mater.}} \textbf{\bibinfo{volume}{8}}, \bibinfo{pages}{183} (\bibinfo{year}{2022}).

\bibitem{hohenberg1964}
\bibinfo{author}{Hohenberg, P.} \& \bibinfo{author}{Kohn, W.}
\newblock \bibinfo{title}{Inhomogeneous electron gas}.
\newblock \emph{\bibinfo{journal}{Phys. Rev.}} \textbf{\bibinfo{volume}{136}}, \bibinfo{pages}{B864--B871} (\bibinfo{year}{1964}).

\bibitem{kohn1965}
\bibinfo{author}{Kohn, W.} \& \bibinfo{author}{Sham, L.~J.}
\newblock \bibinfo{title}{Self-consistent equations including exchange and correlation effects}.
\newblock \emph{\bibinfo{journal}{Phys. Rev.}} \textbf{\bibinfo{volume}{140}}, \bibinfo{pages}{A1133--A1138} (\bibinfo{year}{1965}).

\bibitem{jorgensen2020deepdft}
\bibinfo{author}{J{\o}rgensen, P.~B.} \& \bibinfo{author}{Bhowmik, A.}
\newblock \bibinfo{title}{{DeepDFT}: neural message passing network for accurate charge density prediction}.
\newblock \bibinfo{howpublished}{Preprint at \href{https://arxiv.org/abs/2011.03346}{https://arxiv.org/abs/2011.03346}} (\bibinfo{year}{2020}).

\bibitem{koker2024charge3net}
\bibinfo{author}{Koker, T.}, \bibinfo{author}{Quigley, K.}, \bibinfo{author}{Taw, E.}, \bibinfo{author}{Tibbetts, K.} \& \bibinfo{author}{Li, L.}
\newblock \bibinfo{title}{Higher-order equivariant neural networks for charge density prediction in materials}.
\newblock \emph{\bibinfo{journal}{npj Comput. Mater.}} \textbf{\bibinfo{volume}{10}}, \bibinfo{pages}{161} (\bibinfo{year}{2024}).

\bibitem{li2025superres}
\bibinfo{author}{Li, C.}, \bibinfo{author}{Sharir, O.}, \bibinfo{author}{Yuan, S.} \& \bibinfo{author}{Chan, G. K.-L.}
\newblock \bibinfo{title}{Image super-resolution inspired electron density prediction}.
\newblock \emph{\bibinfo{journal}{Nat. Commun.}} \textbf{\bibinfo{volume}{16}}, \bibinfo{pages}{4811} (\bibinfo{year}{2025}).

\bibitem{edengnn2026}
\bibinfo{author}{Li, X.} \emph{et~al.}
\newblock \bibinfo{title}{Efficient equivariant framework for universal charge density prediction}.
\newblock \emph{\bibinfo{journal}{Nat. Mach. Intell.}} \textbf{\bibinfo{volume}{8}}, \bibinfo{pages}{1745--1755} (\bibinfo{year}{2026}).

\bibitem{woo2026transformer}
\bibinfo{author}{Woo, J.}
\newblock \bibinfo{title}{Transformer-inspired architectures make machine-learned electron densities accurate and transferable enough to bypass self-consistency}.
\newblock \bibinfo{howpublished}{Preprint at \href{https://arxiv.org/abs/2610.39687}{https://arxiv.org/abs/2610.39687}} (\bibinfo{year}{2026}).

\bibitem{fu2024scdp}
\bibinfo{author}{Fu, X.} \emph{et~al.}
\newblock \bibinfo{title}{A recipe for charge density prediction}.
\newblock In \emph{\bibinfo{booktitle}{Advances in Neural Information Processing Systems}}, vol.~\bibinfo{volume}{37}, \bibinfo{pages}{9727--9752} (\bibinfo{publisher}{Curran Associates}, \bibinfo{year}{2024}).

\bibitem{elsborg2025electra}
\bibinfo{author}{Elsborg, J.}, \bibinfo{author}{Thiede, L.}, \bibinfo{author}{Aspuru-Guzik, A.}, \bibinfo{author}{Vegge, T.} \& \bibinfo{author}{Bhowmik, A.}
\newblock \bibinfo{title}{{ELECTRA}: a {C}artesian network for {3D} charge density prediction with floating orbitals}.
\newblock In \emph{\bibinfo{booktitle}{Advances in Neural Information Processing Systems}}, vol.~\bibinfo{volume}{38}, \bibinfo{pages}{31897--31926} (\bibinfo{publisher}{Curran Associates}, \bibinfo{year}{2025}).

\bibitem{boa2026}
\bibinfo{author}{Klockow, M.~V.}, \bibinfo{author}{Ickler, M.~K.}, \bibinfo{author}{Lippmann, P.} \& \bibinfo{author}{Hamprecht, F.~A.}
\newblock \bibinfo{title}{A function-centric graph neural network approach for predicting electron densities}.
\newblock In \emph{\bibinfo{booktitle}{Proc. 14th International Conference on Learning Representations}}, \bibinfo{pages}{69454--69477} (\bibinfo{publisher}{ICLR}, \bibinfo{year}{2026}).

\bibitem{elsborg2026electrafi}
\bibinfo{author}{Elsborg, J.} \emph{et~al.}
\newblock \bibinfo{title}{Global plane waves from local {G}aussians: periodic charge densities in a blink}.
\newblock In \emph{\bibinfo{booktitle}{Proc. 43rd International Conference on Machine Learning}}, vol. \bibinfo{volume}{306}, \bibinfo{pages}{27992--28020} (\bibinfo{publisher}{PMLR}, \bibinfo{year}{2026}).

\bibitem{kim2024gpwno}
\bibinfo{author}{Kim, S.} \& \bibinfo{author}{Ahn, S.}
\newblock \bibinfo{title}{{G}aussian plane-wave neural operator for electron density estimation}.
\newblock In \emph{\bibinfo{booktitle}{Proc. 41st International Conference on Machine Learning}}, vol. \bibinfo{volume}{235}, \bibinfo{pages}{23805--23824} (\bibinfo{publisher}{PMLR}, \bibinfo{year}{2024}).

\bibitem{li2021fno}
\bibinfo{author}{Li, Z.} \emph{et~al.}
\newblock \bibinfo{title}{{F}ourier neural operator for parametric partial differential equations}.
\newblock In \emph{\bibinfo{booktitle}{Proc. 9th International Conference on Learning Representations}} (\bibinfo{publisher}{ICLR}, \bibinfo{year}{2021}).

\bibitem{cheng2023infgcn}
\bibinfo{author}{Cheng, C.} \& \bibinfo{author}{Peng, J.}
\newblock \bibinfo{title}{Equivariant neural operator learning with graphon convolution}.
\newblock In \emph{\bibinfo{booktitle}{Advances in Neural Information Processing Systems}}, vol.~\bibinfo{volume}{36}, \bibinfo{pages}{61960--61984} (\bibinfo{publisher}{Curran Associates}, \bibinfo{year}{2023}).

\bibitem{dpa3density2026}
\bibinfo{author}{Liu, Y.} \emph{et~al.}
\newblock \bibinfo{title}{Learning electron density with virtual atoms for transferable atomistic representations}.
\newblock \bibinfo{howpublished}{Preprint at \href{https://arxiv.org/abs/2610.14521}{https://arxiv.org/abs/2610.14521}} (\bibinfo{year}{2026}).

\bibitem{eacnet2025}
\bibinfo{author}{Qin, X.}, \bibinfo{author}{Lv, T.} \& \bibinfo{author}{Zhong, Z.}
\newblock \bibinfo{title}{{EAC-Net}: predicting real-space charge density via equivariant atomic contributions}.
\newblock \emph{\bibinfo{journal}{J. Chem. Theory Comput.}} \textbf{\bibinfo{volume}{22}}, \bibinfo{pages}{4813--4821} (\bibinfo{year}{2026}).

\bibitem{pegolo2026petrho}
\bibinfo{author}{Pegolo, P.}, \bibinfo{author}{Abbott, J.~W.} \& \bibinfo{author}{Ceriotti, M.}
\newblock \bibinfo{title}{A general-purpose electron density model for molecular chemistry}.
\newblock \bibinfo{howpublished}{Preprint at \href{https://arxiv.org/abs/2611.34732}{https://arxiv.org/abs/2611.34732}} (\bibinfo{year}{2026}).

\bibitem{khan2026ksfno}
\bibinfo{author}{Khan, D.} \emph{et~al.}
\newblock \bibinfo{title}{Learning the {K}ohn--{S}ham map with neural operators for quasi-linear scaling density functional theory}.
\newblock \bibinfo{howpublished}{Preprint at \href{https://arxiv.org/abs/2608.23895}{https://arxiv.org/abs/2608.23895}} (\bibinfo{year}{2026}).

\bibitem{chen2022m3gnet}
\bibinfo{author}{Chen, C.} \& \bibinfo{author}{Ong, S.~P.}
\newblock \bibinfo{title}{A universal graph deep learning interatomic potential for the periodic table}.
\newblock \emph{\bibinfo{journal}{Nat. Comput. Sci.}} \textbf{\bibinfo{volume}{2}}, \bibinfo{pages}{718--728} (\bibinfo{year}{2022}).

\bibitem{deng2023chgnet}
\bibinfo{author}{Deng, B.} \emph{et~al.}
\newblock \bibinfo{title}{{CHGNet} as a pretrained universal neural network potential for charge-informed atomistic modelling}.
\newblock \emph{\bibinfo{journal}{Nat. Mach. Intell.}} \textbf{\bibinfo{volume}{5}}, \bibinfo{pages}{1031--1041} (\bibinfo{year}{2023}).

\bibitem{batatia2023mace}
\bibinfo{author}{Batatia, I.} \emph{et~al.}
\newblock \bibinfo{title}{A foundation model for atomistic materials chemistry}.
\newblock \emph{\bibinfo{journal}{J. Chem. Phys.}} \textbf{\bibinfo{volume}{163}}, \bibinfo{pages}{184110} (\bibinfo{year}{2025}).

\bibitem{wood2025uma}
\bibinfo{author}{Wood, B.~M.} \emph{et~al.}
\newblock \bibinfo{title}{{UMA}: a family of universal models for atoms}.
\newblock In \emph{\bibinfo{booktitle}{Advances in Neural Information Processing Systems}}, vol.~\bibinfo{volume}{38}, \bibinfo{pages}{143528--143564} (\bibinfo{publisher}{Curran Associates}, \bibinfo{year}{2025}).

\bibitem{lee2024deepscf}
\bibinfo{author}{Lee, R.-G.} \& \bibinfo{author}{Kim, Y.-H.}
\newblock \bibinfo{title}{Convolutional network learning of self-consistent electron density via grid-projected atomic fingerprints}.
\newblock \emph{\bibinfo{journal}{npj Comput. Mater.}} \textbf{\bibinfo{volume}{10}}, \bibinfo{pages}{248} (\bibinfo{year}{2024}).

\bibitem{efno2026}
\bibinfo{author}{Bosch, N.}, \bibinfo{author}{Schmitz, N.~F.} \& \bibinfo{author}{Herbst, M.~F.}
\newblock \bibinfo{title}{{E}uclidean {F}ourier neural operators}.
\newblock \bibinfo{howpublished}{Preprint at \href{https://arxiv.org/abs/2608.28425}{https://arxiv.org/abs/2608.28425}} (\bibinfo{year}{2026}).

\bibitem{rosen2021qmof}
\bibinfo{author}{Rosen, A.~S.} \emph{et~al.}
\newblock \bibinfo{title}{Machine learning the quantum-chemical properties of metal--organic frameworks for accelerated materials discovery}.
\newblock \emph{\bibinfo{journal}{Matter}} \textbf{\bibinfo{volume}{4}}, \bibinfo{pages}{1578--1597} (\bibinfo{year}{2021}).

\bibitem{jain2013mp}
\bibinfo{author}{Jain, A.} \emph{et~al.}
\newblock \bibinfo{title}{Commentary: {T}he {M}aterials {P}roject: a materials genome approach to accelerating materials innovation}.
\newblock \emph{\bibinfo{journal}{APL Mater.}} \textbf{\bibinfo{volume}{1}}, \bibinfo{pages}{011002} (\bibinfo{year}{2013}).

\bibitem{shen2022mpchg}
\bibinfo{author}{Shen, J.-X.} \emph{et~al.}
\newblock \bibinfo{title}{A representation-independent electronic charge density database for crystalline materials}.
\newblock \emph{\bibinfo{journal}{Sci. Data}} \textbf{\bibinfo{volume}{9}}, \bibinfo{pages}{661} (\bibinfo{year}{2022}).

\bibitem{wang2022cubic}
\bibinfo{author}{Wang, F.~Q.}, \bibinfo{author}{Choudhary, K.}, \bibinfo{author}{Liu, Y.}, \bibinfo{author}{Hu, J.} \& \bibinfo{author}{Hu, M.}
\newblock \bibinfo{title}{Large scale dataset of real space electronic charge density of cubic inorganic materials from density functional theory ({DFT}) calculations}.
\newblock \emph{\bibinfo{journal}{Sci. Data}} \textbf{\bibinfo{volume}{9}}, \bibinfo{pages}{59} (\bibinfo{year}{2022}).

\bibitem{ramakrishnan2014qm9}
\bibinfo{author}{Ramakrishnan, R.}, \bibinfo{author}{Dral, P.~O.}, \bibinfo{author}{Rupp, M.} \& \bibinfo{author}{von Lilienfeld, O.~A.}
\newblock \bibinfo{title}{Quantum chemistry structures and properties of 134 kilo molecules}.
\newblock \emph{\bibinfo{journal}{Sci. Data}} \textbf{\bibinfo{volume}{1}}, \bibinfo{pages}{140022} (\bibinfo{year}{2014}).

\bibitem{jorgensen2022data_qm9}
\bibinfo{author}{J{\o}rgensen, P.~B.} \& \bibinfo{author}{Bhowmik, A.}
\newblock \bibinfo{title}{{QM9} charge densities and energies calculated with {VASP}}.
\newblock \bibinfo{howpublished}{Technical University of Denmark \href{https://doi.org/10.11583/DTU.16794500}{https://doi.org/10.11583/DTU.16794500}} (\bibinfo{year}{2022}).

\bibitem{rosen2022qmof}
\bibinfo{author}{Rosen, A.~S.} \emph{et~al.}
\newblock \bibinfo{title}{High-throughput predictions of metal--organic framework electronic properties: theoretical challenges, graph neural networks, and data exploration}.
\newblock \emph{\bibinfo{journal}{npj Comput. Mater.}} \textbf{\bibinfo{volume}{8}}, \bibinfo{pages}{112} (\bibinfo{year}{2022}).

\bibitem{chen2025ecd}
\bibinfo{author}{Chen, P.} \emph{et~al.}
\newblock \bibinfo{title}{{ECD}: a machine learning benchmark for predicting enhanced-precision electronic charge density in crystalline inorganic materials}.
\newblock In \emph{\bibinfo{booktitle}{Proc. 13th International Conference on Learning Representations}}, \bibinfo{pages}{4914--4932} (\bibinfo{publisher}{ICLR}, \bibinfo{year}{2025}).

\bibitem{jorgensen2022data_ec}
\bibinfo{author}{J{\o}rgensen, P.~B.} \& \bibinfo{author}{Bhowmik, A.}
\newblock \bibinfo{title}{Ethylene carbonate molecular dynamics}.
\newblock \bibinfo{howpublished}{Technical University of Denmark \href{https://doi.org/10.11583/DTU.16691825}{https://doi.org/10.11583/DTU.16691825}} (\bibinfo{year}{2022}).

\bibitem{jorgensen2022data_nmc}
\bibinfo{author}{J{\o}rgensen, P.~B.} \& \bibinfo{author}{Bhowmik, A.}
\newblock \bibinfo{title}{{NMC} {L}i-ion battery cathode energies and charge densities}.
\newblock \bibinfo{howpublished}{Technical University of Denmark \href{https://doi.org/10.11583/DTU.16837721}{https://doi.org/10.11583/DTU.16837721}} (\bibinfo{year}{2022}).

\bibitem{bogojeski2020}
\bibinfo{author}{Bogojeski, M.}, \bibinfo{author}{Vogt-Maranto, L.}, \bibinfo{author}{Tuckerman, M.~E.}, \bibinfo{author}{M{\"u}ller, K.-R.} \& \bibinfo{author}{Burke, K.}
\newblock \bibinfo{title}{Quantum chemical accuracy from density functional approximations via machine learning}.
\newblock \emph{\bibinfo{journal}{Nat. Commun.}} \textbf{\bibinfo{volume}{11}}, \bibinfo{pages}{5223} (\bibinfo{year}{2020}).

\bibitem{brockherde2017}
\bibinfo{author}{Brockherde, F.} \emph{et~al.}
\newblock \bibinfo{title}{Bypassing the {K}ohn--{S}ham equations with machine learning}.
\newblock \emph{\bibinfo{journal}{Nat. Commun.}} \textbf{\bibinfo{volume}{8}}, \bibinfo{pages}{872} (\bibinfo{year}{2017}).

\bibitem{watanabe2011potential}
\bibinfo{author}{Watanabe, T.}, \bibinfo{author}{Manz, T.~A.} \& \bibinfo{author}{Sholl, D.~S.}
\newblock \bibinfo{title}{Accurate treatment of electrostatics during molecular adsorption in nanoporous crystals without assigning point charges to framework atoms}.
\newblock \emph{\bibinfo{journal}{J. Phys. Chem. C}} \textbf{\bibinfo{volume}{115}}, \bibinfo{pages}{4824--4836} (\bibinfo{year}{2011}).

\bibitem{vaidhyanathan2010co2}
\bibinfo{author}{Vaidhyanathan, R.} \emph{et~al.}
\newblock \bibinfo{title}{Direct observation and quantification of {CO$_2$} binding within an amine-functionalized nanoporous solid}.
\newblock \emph{\bibinfo{journal}{Science}} \textbf{\bibinfo{volume}{330}}, \bibinfo{pages}{650--653} (\bibinfo{year}{2010}).

\bibitem{focassio2023}
\bibinfo{author}{Focassio, B.}, \bibinfo{author}{Domina, M.}, \bibinfo{author}{Patil, U.}, \bibinfo{author}{Fazzio, A.} \& \bibinfo{author}{Sanvito, S.}
\newblock \bibinfo{title}{Linear {J}acobi--{L}egendre expansion of the charge density for machine learning-accelerated electronic structure calculations}.
\newblock \emph{\bibinfo{journal}{npj Comput. Mater.}} \textbf{\bibinfo{volume}{9}}, \bibinfo{pages}{87} (\bibinfo{year}{2023}).

\bibitem{krivy1976niggli}
\bibinfo{author}{K{\v{r}}iv{\'y}, I.} \& \bibinfo{author}{Gruber, B.}
\newblock \bibinfo{title}{A unified algorithm for determining the reduced ({N}iggli) cell}.
\newblock \emph{\bibinfo{journal}{Acta Crystallogr. A}} \textbf{\bibinfo{volume}{32}}, \bibinfo{pages}{297--298} (\bibinfo{year}{1976}).

\bibitem{hendrycks2016gelu}
\bibinfo{author}{Hendrycks, D.} \& \bibinfo{author}{Gimpel, K.}
\newblock \bibinfo{title}{{G}aussian error linear units ({GELUs})}.
\newblock \bibinfo{howpublished}{Preprint at \href{https://arxiv.org/abs/1606.08415}{https://arxiv.org/abs/1606.08415}} (\bibinfo{year}{2016}).

\bibitem{jordan2024muon}
\bibinfo{author}{Jordan, K.} \emph{et~al.}
\newblock \bibinfo{title}{Muon: an optimizer for hidden layers in neural networks}.
\newblock \bibinfo{howpublished}{\href{https://kellerjordan.github.io/posts/muon/}{https://kellerjordan.github.io/\allowbreak posts/muon/}} (\bibinfo{year}{2024}).

\bibitem{kingma2015adam}
\bibinfo{author}{Kingma, D.~P.} \& \bibinfo{author}{Ba, J.}
\newblock \bibinfo{title}{Adam: a method for stochastic optimization}.
\newblock In \emph{\bibinfo{booktitle}{Proc. 3rd International Conference on Learning Representations}} (\bibinfo{publisher}{ICLR}, \bibinfo{year}{2015}).

\bibitem{paszke2019pytorch}
\bibinfo{author}{Paszke, A.} \emph{et~al.}
\newblock \bibinfo{title}{{PyTorch}: an imperative style, high-performance deep learning library}.
\newblock In \emph{\bibinfo{booktitle}{Advances in Neural Information Processing Systems}}, vol.~\bibinfo{volume}{32} (\bibinfo{publisher}{Curran Associates}, \bibinfo{year}{2019}).

\bibitem{ong2013pymatgen}
\bibinfo{author}{Ong, S.~P.} \emph{et~al.}
\newblock \bibinfo{title}{{P}ython {M}aterials {G}enomics (pymatgen): a robust, open-source python library for materials analysis}.
\newblock \emph{\bibinfo{journal}{Comput. Mater. Sci.}} \textbf{\bibinfo{volume}{68}}, \bibinfo{pages}{314--319} (\bibinfo{year}{2013}).

\bibitem{kresse1996vasp}
\bibinfo{author}{Kresse, G.} \& \bibinfo{author}{Furthm{\"u}ller, J.}
\newblock \bibinfo{title}{Efficient iterative schemes for \textit{ab initio} total-energy calculations using a plane-wave basis set}.
\newblock \emph{\bibinfo{journal}{Phys. Rev. B}} \textbf{\bibinfo{volume}{54}}, \bibinfo{pages}{11169--11186} (\bibinfo{year}{1996}).

\bibitem{blochl1994paw}
\bibinfo{author}{Bl{\"o}chl, P.~E.}
\newblock \bibinfo{title}{Projector augmented-wave method}.
\newblock \emph{\bibinfo{journal}{Phys. Rev. B}} \textbf{\bibinfo{volume}{50}}, \bibinfo{pages}{17953--17979} (\bibinfo{year}{1994}).

\bibitem{kresse1999paw}
\bibinfo{author}{Kresse, G.} \& \bibinfo{author}{Joubert, D.}
\newblock \bibinfo{title}{From ultrasoft pseudopotentials to the projector augmented-wave method}.
\newblock \emph{\bibinfo{journal}{Phys. Rev. B}} \textbf{\bibinfo{volume}{59}}, \bibinfo{pages}{1758--1775} (\bibinfo{year}{1999}).

\bibitem{perdew1996pbe}
\bibinfo{author}{Perdew, J.~P.}, \bibinfo{author}{Burke, K.} \& \bibinfo{author}{Ernzerhof, M.}
\newblock \bibinfo{title}{Generalized gradient approximation made simple}.
\newblock \emph{\bibinfo{journal}{Phys. Rev. Lett.}} \textbf{\bibinfo{volume}{77}}, \bibinfo{pages}{3865--3868} (\bibinfo{year}{1996}).

\bibitem{dudarev1998}
\bibinfo{author}{Dudarev, S.~L.}, \bibinfo{author}{Botton, G.~A.}, \bibinfo{author}{Savrasov, S.~Y.}, \bibinfo{author}{Humphreys, C.~J.} \& \bibinfo{author}{Sutton, A.~P.}
\newblock \bibinfo{title}{Electron-energy-loss spectra and the structural stability of nickel oxide: an {LSDA+U} study}.
\newblock \emph{\bibinfo{journal}{Phys. Rev. B}} \textbf{\bibinfo{volume}{57}}, \bibinfo{pages}{1505--1509} (\bibinfo{year}{1998}).

\bibitem{mortensen2024gpaw}
\bibinfo{author}{Mortensen, J.~J.} \emph{et~al.}
\newblock \bibinfo{title}{{GPAW}: an open {P}ython package for electronic structure calculations}.
\newblock \emph{\bibinfo{journal}{J. Chem. Phys.}} \textbf{\bibinfo{volume}{160}}, \bibinfo{pages}{092503} (\bibinfo{year}{2024}).

\bibitem{rappe1992uff}
\bibinfo{author}{Rappe, A.~K.}, \bibinfo{author}{Casewit, C.~J.}, \bibinfo{author}{Colwell, K.~S.}, \bibinfo{author}{Goddard, W.~A., III} \& \bibinfo{author}{Skiff, W.~M.}
\newblock \bibinfo{title}{{UFF}, a full periodic table force field for molecular mechanics and molecular dynamics simulations}.
\newblock \emph{\bibinfo{journal}{J. Am. Chem. Soc.}} \textbf{\bibinfo{volume}{114}}, \bibinfo{pages}{10024--10035} (\bibinfo{year}{1992}).

\bibitem{potoff2001trappe}
\bibinfo{author}{Potoff, J.~J.} \& \bibinfo{author}{Siepmann, J.~I.}
\newblock \bibinfo{title}{Vapor--liquid equilibria of mixtures containing alkanes, carbon dioxide, and nitrogen}.
\newblock \emph{\bibinfo{journal}{AIChE J.}} \textbf{\bibinfo{volume}{47}}, \bibinfo{pages}{1676--1682} (\bibinfo{year}{2001}).

\bibitem{widom1963}
\bibinfo{author}{Widom, B.}
\newblock \bibinfo{title}{Some topics in the theory of fluids}.
\newblock \emph{\bibinfo{journal}{J. Chem. Phys.}} \textbf{\bibinfo{volume}{39}}, \bibinfo{pages}{2808--2812} (\bibinfo{year}{1963}).

\bibitem{bachlechner2021rezero}
\bibinfo{author}{Bachlechner, T.}, \bibinfo{author}{Majumder, B.~P.}, \bibinfo{author}{Mao, H.}, \bibinfo{author}{Cottrell, G.} \& \bibinfo{author}{McAuley, J.}
\newblock \bibinfo{title}{{ReZero} is all you need: fast convergence at large depth}.
\newblock In \emph{\bibinfo{booktitle}{Proc. 37th Conference on Uncertainty in Artificial Intelligence}}, vol. \bibinfo{volume}{161}, \bibinfo{pages}{1352--1361} (\bibinfo{publisher}{PMLR}, \bibinfo{year}{2021}).

\bibitem{giannozzi2009qe}
\bibinfo{author}{Giannozzi, P.} \emph{et~al.}
\newblock \bibinfo{title}{{QUANTUM ESPRESSO}: a modular and open-source software project for quantum simulations of materials}.
\newblock \emph{\bibinfo{journal}{J. Phys. Condens. Matter}} \textbf{\bibinfo{volume}{21}}, \bibinfo{pages}{395502} (\bibinfo{year}{2009}).

\end{thebibliography}


\begin{thebibliography}{10}
\expandafter\ifx\csname url\endcsname\relax
  \def\url#1{\texttt{#1}}\fi
\expandafter\ifx\csname urlprefix\endcsname\relax\def\urlprefix{URL }\fi
\providecommand{\bibinfo}[2]{#2}
\providecommand{\eprint}[2][]{\url{#2}}

\bibitem{kim2024gpwno}
\bibinfo{author}{Kim, S.} \& \bibinfo{author}{Ahn, S.}
\newblock \bibinfo{title}{{G}aussian plane-wave neural operator for electron density estimation}.
\newblock In \emph{\bibinfo{booktitle}{Proc. 41st International Conference on Machine Learning}}, vol. \bibinfo{volume}{235}, \bibinfo{pages}{23805--23824} (\bibinfo{publisher}{PMLR}, \bibinfo{year}{2024}).

\bibitem{jain2013mp}
\bibinfo{author}{Jain, A.} \emph{et~al.}
\newblock \bibinfo{title}{Commentary: {T}he {M}aterials {P}roject: a materials genome approach to accelerating materials innovation}.
\newblock \emph{\bibinfo{journal}{APL Mater.}} \textbf{\bibinfo{volume}{1}}, \bibinfo{pages}{011002} (\bibinfo{year}{2013}).

\bibitem{shen2022mpchg}
\bibinfo{author}{Shen, J.-X.} \emph{et~al.}
\newblock \bibinfo{title}{A representation-independent electronic charge density database for crystalline materials}.
\newblock \emph{\bibinfo{journal}{Sci. Data}} \textbf{\bibinfo{volume}{9}}, \bibinfo{pages}{661} (\bibinfo{year}{2022}).

\bibitem{koker2024charge3net}
\bibinfo{author}{Koker, T.}, \bibinfo{author}{Quigley, K.}, \bibinfo{author}{Taw, E.}, \bibinfo{author}{Tibbetts, K.} \& \bibinfo{author}{Li, L.}
\newblock \bibinfo{title}{Higher-order equivariant neural networks for charge density prediction in materials}.
\newblock \emph{\bibinfo{journal}{npj Comput. Mater.}} \textbf{\bibinfo{volume}{10}}, \bibinfo{pages}{161} (\bibinfo{year}{2024}).

\bibitem{wang2022cubic}
\bibinfo{author}{Wang, F.~Q.}, \bibinfo{author}{Choudhary, K.}, \bibinfo{author}{Liu, Y.}, \bibinfo{author}{Hu, J.} \& \bibinfo{author}{Hu, M.}
\newblock \bibinfo{title}{Large scale dataset of real space electronic charge density of cubic inorganic materials from density functional theory ({DFT}) calculations}.
\newblock \emph{\bibinfo{journal}{Sci. Data}} \textbf{\bibinfo{volume}{9}}, \bibinfo{pages}{59} (\bibinfo{year}{2022}).

\bibitem{elsborg2026electrafi}
\bibinfo{author}{Elsborg, J.} \emph{et~al.}
\newblock \bibinfo{title}{Global plane waves from local {G}aussians: periodic charge densities in a blink}.
\newblock In \emph{\bibinfo{booktitle}{Proc. 43rd International Conference on Machine Learning}}, vol. \bibinfo{volume}{306}, \bibinfo{pages}{27992--28020} (\bibinfo{publisher}{PMLR}, \bibinfo{year}{2026}).

\bibitem{togo2024spglib}
\bibinfo{author}{Togo, A.}, \bibinfo{author}{Shinohara, K.} \& \bibinfo{author}{Tanaka, I.}
\newblock \bibinfo{title}{Spglib: a software library for crystal symmetry search}.
\newblock \emph{\bibinfo{journal}{Sci. Technol. Adv. Mater. Methods}} \textbf{\bibinfo{volume}{4}}, \bibinfo{pages}{2384822} (\bibinfo{year}{2024}).

\bibitem{jorgensen2022data_qm9}
\bibinfo{author}{J{\o}rgensen, P.~B.} \& \bibinfo{author}{Bhowmik, A.}
\newblock \bibinfo{title}{{QM9} charge densities and energies calculated with {VASP}}.
\newblock \bibinfo{howpublished}{Technical University of Denmark \href{https://doi.org/10.11583/DTU.16794500}{https://doi.org/10.11583/DTU.16794500}} (\bibinfo{year}{2022}).

\bibitem{jorgensen2022equivariant}
\bibinfo{author}{J{\o}rgensen, P.~B.} \& \bibinfo{author}{Bhowmik, A.}
\newblock \bibinfo{title}{Equivariant graph neural networks for fast electron density estimation of molecules, liquids, and solids}.
\newblock \emph{\bibinfo{journal}{npj Comput. Mater.}} \textbf{\bibinfo{volume}{8}}, \bibinfo{pages}{183} (\bibinfo{year}{2022}).

\bibitem{ramakrishnan2014qm9}
\bibinfo{author}{Ramakrishnan, R.}, \bibinfo{author}{Dral, P.~O.}, \bibinfo{author}{Rupp, M.} \& \bibinfo{author}{von Lilienfeld, O.~A.}
\newblock \bibinfo{title}{Quantum chemistry structures and properties of 134 kilo molecules}.
\newblock \emph{\bibinfo{journal}{Sci. Data}} \textbf{\bibinfo{volume}{1}}, \bibinfo{pages}{140022} (\bibinfo{year}{2014}).

\bibitem{boa2026}
\bibinfo{author}{Klockow, M.~V.}, \bibinfo{author}{Ickler, M.~K.}, \bibinfo{author}{Lippmann, P.} \& \bibinfo{author}{Hamprecht, F.~A.}
\newblock \bibinfo{title}{A function-centric graph neural network approach for predicting electron densities}.
\newblock In \emph{\bibinfo{booktitle}{Proc. 14th International Conference on Learning Representations}}, \bibinfo{pages}{69454--69477} (\bibinfo{publisher}{ICLR}, \bibinfo{year}{2026}).

\bibitem{rosen2021qmof}
\bibinfo{author}{Rosen, A.~S.} \emph{et~al.}
\newblock \bibinfo{title}{Machine learning the quantum-chemical properties of metal--organic frameworks for accelerated materials discovery}.
\newblock \emph{\bibinfo{journal}{Matter}} \textbf{\bibinfo{volume}{4}}, \bibinfo{pages}{1578--1597} (\bibinfo{year}{2021}).

\bibitem{rosen2022qmof}
\bibinfo{author}{Rosen, A.~S.} \emph{et~al.}
\newblock \bibinfo{title}{High-throughput predictions of metal--organic framework electronic properties: theoretical challenges, graph neural networks, and data exploration}.
\newblock \emph{\bibinfo{journal}{npj Comput. Mater.}} \textbf{\bibinfo{volume}{8}}, \bibinfo{pages}{112} (\bibinfo{year}{2022}).

\bibitem{grimme2010d3}
\bibinfo{author}{Grimme, S.}, \bibinfo{author}{Antony, J.}, \bibinfo{author}{Ehrlich, S.} \& \bibinfo{author}{Krieg, H.}
\newblock \bibinfo{title}{A consistent and accurate ab initio parametrization of density functional dispersion correction ({DFT-D}) for the 94 elements {H}--{Pu}}.
\newblock \emph{\bibinfo{journal}{J. Chem. Phys.}} \textbf{\bibinfo{volume}{132}}, \bibinfo{pages}{154104} (\bibinfo{year}{2010}).

\bibitem{grimme2011bj}
\bibinfo{author}{Grimme, S.}, \bibinfo{author}{Ehrlich, S.} \& \bibinfo{author}{Goerigk, L.}
\newblock \bibinfo{title}{Effect of the damping function in dispersion corrected density functional theory}.
\newblock \emph{\bibinfo{journal}{J. Comput. Chem.}} \textbf{\bibinfo{volume}{32}}, \bibinfo{pages}{1456--1465} (\bibinfo{year}{2011}).

\bibitem{groom2016csd}
\bibinfo{author}{Groom, C.~R.}, \bibinfo{author}{Bruno, I.~J.}, \bibinfo{author}{Lightfoot, M.~P.} \& \bibinfo{author}{Ward, S.~C.}
\newblock \bibinfo{title}{The {C}ambridge {S}tructural {D}atabase}.
\newblock \emph{\bibinfo{journal}{Acta Crystallogr. B}} \textbf{\bibinfo{volume}{72}}, \bibinfo{pages}{171--179} (\bibinfo{year}{2016}).

\bibitem{bucior2019mofid}
\bibinfo{author}{Bucior, B.~J.} \emph{et~al.}
\newblock \bibinfo{title}{Identification schemes for metal--organic frameworks to enable rapid search and cheminformatics analysis}.
\newblock \emph{\bibinfo{journal}{Cryst. Growth Des.}} \textbf{\bibinfo{volume}{19}}, \bibinfo{pages}{6682--6697} (\bibinfo{year}{2019}).

\bibitem{chen2025ecd}
\bibinfo{author}{Chen, P.} \emph{et~al.}
\newblock \bibinfo{title}{{ECD}: a machine learning benchmark for predicting enhanced-precision electronic charge density in crystalline inorganic materials}.
\newblock In \emph{\bibinfo{booktitle}{Proc. 13th International Conference on Learning Representations}}, \bibinfo{pages}{4914--4932} (\bibinfo{publisher}{ICLR}, \bibinfo{year}{2025}).

\bibitem{heyd2003hse}
\bibinfo{author}{Heyd, J.}, \bibinfo{author}{Scuseria, G.~E.} \& \bibinfo{author}{Ernzerhof, M.}
\newblock \bibinfo{title}{Hybrid functionals based on a screened {C}oulomb potential}.
\newblock \emph{\bibinfo{journal}{J. Chem. Phys.}} \textbf{\bibinfo{volume}{118}}, \bibinfo{pages}{8207--8215} (\bibinfo{year}{2003}).

\bibitem{krukau2006hse06}
\bibinfo{author}{Krukau, A.~V.}, \bibinfo{author}{Vydrov, O.~A.}, \bibinfo{author}{Izmaylov, A.~F.} \& \bibinfo{author}{Scuseria, G.~E.}
\newblock \bibinfo{title}{Influence of the exchange screening parameter on the performance of screened hybrid functionals}.
\newblock \emph{\bibinfo{journal}{J. Chem. Phys.}} \textbf{\bibinfo{volume}{125}}, \bibinfo{pages}{224106} (\bibinfo{year}{2006}).

\bibitem{jorgensen2022data_ec}
\bibinfo{author}{J{\o}rgensen, P.~B.} \& \bibinfo{author}{Bhowmik, A.}
\newblock \bibinfo{title}{Ethylene carbonate molecular dynamics}.
\newblock \bibinfo{howpublished}{Technical University of Denmark \href{https://doi.org/10.11583/DTU.16691825}{https://doi.org/10.11583/DTU.16691825}} (\bibinfo{year}{2022}).

\bibitem{jorgensen2022data_nmc}
\bibinfo{author}{J{\o}rgensen, P.~B.} \& \bibinfo{author}{Bhowmik, A.}
\newblock \bibinfo{title}{{NMC} {L}i-ion battery cathode energies and charge densities}.
\newblock \bibinfo{howpublished}{Technical University of Denmark \href{https://doi.org/10.11583/DTU.16837721}{https://doi.org/10.11583/DTU.16837721}} (\bibinfo{year}{2022}).

\bibitem{bogojeski2020}
\bibinfo{author}{Bogojeski, M.}, \bibinfo{author}{Vogt-Maranto, L.}, \bibinfo{author}{Tuckerman, M.~E.}, \bibinfo{author}{M{\"u}ller, K.-R.} \& \bibinfo{author}{Burke, K.}
\newblock \bibinfo{title}{Quantum chemical accuracy from density functional approximations via machine learning}.
\newblock \emph{\bibinfo{journal}{Nat. Commun.}} \textbf{\bibinfo{volume}{11}}, \bibinfo{pages}{5223} (\bibinfo{year}{2020}).

\bibitem{brockherde2017}
\bibinfo{author}{Brockherde, F.} \emph{et~al.}
\newblock \bibinfo{title}{Bypassing the {K}ohn--{S}ham equations with machine learning}.
\newblock \emph{\bibinfo{journal}{Nat. Commun.}} \textbf{\bibinfo{volume}{8}}, \bibinfo{pages}{872} (\bibinfo{year}{2017}).

\bibitem{giannozzi2009qe}
\bibinfo{author}{Giannozzi, P.} \emph{et~al.}
\newblock \bibinfo{title}{{QUANTUM ESPRESSO}: a modular and open-source software project for quantum simulations of materials}.
\newblock \emph{\bibinfo{journal}{J. Phys. Condens. Matter}} \textbf{\bibinfo{volume}{21}}, \bibinfo{pages}{395502} (\bibinfo{year}{2009}).

\bibitem{focassio2023}
\bibinfo{author}{Focassio, B.}, \bibinfo{author}{Domina, M.}, \bibinfo{author}{Patil, U.}, \bibinfo{author}{Fazzio, A.} \& \bibinfo{author}{Sanvito, S.}
\newblock \bibinfo{title}{Linear {J}acobi--{L}egendre expansion of the charge density for machine learning-accelerated electronic structure calculations}.
\newblock \emph{\bibinfo{journal}{npj Comput. Mater.}} \textbf{\bibinfo{volume}{9}}, \bibinfo{pages}{87} (\bibinfo{year}{2023}).

\bibitem{eacnet2025}
\bibinfo{author}{Qin, X.}, \bibinfo{author}{Lv, T.} \& \bibinfo{author}{Zhong, Z.}
\newblock \bibinfo{title}{{EAC-Net}: predicting real-space charge density via equivariant atomic contributions}.
\newblock \emph{\bibinfo{journal}{J. Chem. Theory Comput.}} \textbf{\bibinfo{volume}{22}}, \bibinfo{pages}{4813--4821} (\bibinfo{year}{2026}).

\bibitem{sun2015scan}
\bibinfo{author}{Sun, J.}, \bibinfo{author}{Ruzsinszky, A.} \& \bibinfo{author}{Perdew, J.~P.}
\newblock \bibinfo{title}{Strongly constrained and appropriately normed semilocal density functional}.
\newblock \emph{\bibinfo{journal}{Phys. Rev. Lett.}} \textbf{\bibinfo{volume}{115}}, \bibinfo{pages}{036402} (\bibinfo{year}{2015}).

\bibitem{krivy1976niggli}
\bibinfo{author}{K{\v{r}}iv{\'y}, I.} \& \bibinfo{author}{Gruber, B.}
\newblock \bibinfo{title}{A unified algorithm for determining the reduced ({N}iggli) cell}.
\newblock \emph{\bibinfo{journal}{Acta Crystallogr. A}} \textbf{\bibinfo{volume}{32}}, \bibinfo{pages}{297--298} (\bibinfo{year}{1976}).

\bibitem{kingma2015adam}
\bibinfo{author}{Kingma, D.~P.} \& \bibinfo{author}{Ba, J.}
\newblock \bibinfo{title}{Adam: a method for stochastic optimization}.
\newblock In \emph{\bibinfo{booktitle}{Proc. 3rd International Conference on Learning Representations}} (\bibinfo{publisher}{ICLR}, \bibinfo{year}{2015}).

\bibitem{cheng2023infgcn}
\bibinfo{author}{Cheng, C.} \& \bibinfo{author}{Peng, J.}
\newblock \bibinfo{title}{Equivariant neural operator learning with graphon convolution}.
\newblock In \emph{\bibinfo{booktitle}{Advances in Neural Information Processing Systems}}, vol.~\bibinfo{volume}{36}, \bibinfo{pages}{61960--61984} (\bibinfo{publisher}{Curran Associates}, \bibinfo{year}{2023}).

\bibitem{paddlematerials2026}
\bibinfo{author}{Liu, X.} \emph{et~al.}
\newblock \bibinfo{title}{{PaddleMaterials}: an end-to-end deep learning toolkit for materials science}.
\newblock \bibinfo{howpublished}{Preprint at \href{https://arxiv.org/abs/2611.03154}{https://arxiv.org/abs/2611.03154}} (\bibinfo{year}{2026}).

\bibitem{jorgensen2020deepdft}
\bibinfo{author}{J{\o}rgensen, P.~B.} \& \bibinfo{author}{Bhowmik, A.}
\newblock \bibinfo{title}{{DeepDFT}: neural message passing network for accurate charge density prediction}.
\newblock \bibinfo{howpublished}{Preprint at \href{https://arxiv.org/abs/2011.03346}{https://arxiv.org/abs/2011.03346}} (\bibinfo{year}{2020}).

\bibitem{e3sto2024}
\bibinfo{author}{Mitnikov, I.} \& \bibinfo{author}{Jacobson, J.}
\newblock \bibinfo{title}{{E3STO}: orbital inspired {SE(3)}-equivariant molecular representation for electron density prediction}.
\newblock \bibinfo{howpublished}{Preprint at \href{https://arxiv.org/abs/2410.06119}{https://arxiv.org/abs/2410.06119}} (\bibinfo{year}{2024}).

\bibitem{fu2024scdp}
\bibinfo{author}{Fu, X.} \emph{et~al.}
\newblock \bibinfo{title}{A recipe for charge density prediction}.
\newblock In \emph{\bibinfo{booktitle}{Advances in Neural Information Processing Systems}}, vol.~\bibinfo{volume}{37}, \bibinfo{pages}{9727--9752} (\bibinfo{publisher}{Curran Associates}, \bibinfo{year}{2024}).

\bibitem{mortensen2024gpaw}
\bibinfo{author}{Mortensen, J.~J.} \emph{et~al.}
\newblock \bibinfo{title}{{GPAW}: an open {P}ython package for electronic structure calculations}.
\newblock \emph{\bibinfo{journal}{J. Chem. Phys.}} \textbf{\bibinfo{volume}{160}}, \bibinfo{pages}{092503} (\bibinfo{year}{2024}).

\bibitem{marenich2012cm5}
\bibinfo{author}{Marenich, A.~V.}, \bibinfo{author}{Jerome, S.~V.}, \bibinfo{author}{Cramer, C.~J.} \& \bibinfo{author}{Truhlar, D.~G.}
\newblock \bibinfo{title}{Charge model 5: an extension of {H}irshfeld population analysis for the accurate description of molecular interactions in gaseous and condensed phases}.
\newblock \emph{\bibinfo{journal}{J. Chem. Theory Comput.}} \textbf{\bibinfo{volume}{8}}, \bibinfo{pages}{527--541} (\bibinfo{year}{2012}).

\bibitem{vaidhyanathan2010co2}
\bibinfo{author}{Vaidhyanathan, R.} \emph{et~al.}
\newblock \bibinfo{title}{Direct observation and quantification of {CO$_2$} binding within an amine-functionalized nanoporous solid}.
\newblock \emph{\bibinfo{journal}{Science}} \textbf{\bibinfo{volume}{330}}, \bibinfo{pages}{650--653} (\bibinfo{year}{2010}).

\bibitem{ong2013pymatgen}
\bibinfo{author}{Ong, S.~P.} \emph{et~al.}
\newblock \bibinfo{title}{{P}ython {M}aterials {G}enomics (pymatgen): a robust, open-source python library for materials analysis}.
\newblock \emph{\bibinfo{journal}{Comput. Mater. Sci.}} \textbf{\bibinfo{volume}{68}}, \bibinfo{pages}{314--319} (\bibinfo{year}{2013}).

\bibitem{ran2024raspa3}
\bibinfo{author}{Ran, Y.~A.} \emph{et~al.}
\newblock \bibinfo{title}{{RASPA3}: a {Monte Carlo} code for computing adsorption and diffusion in nanoporous materials and thermodynamics properties of fluids}.
\newblock \emph{\bibinfo{journal}{J. Chem. Phys.}} \textbf{\bibinfo{volume}{161}}, \bibinfo{pages}{114106} (\bibinfo{year}{2024}).

\bibitem{jordan2024muon}
\bibinfo{author}{Jordan, K.} \emph{et~al.}
\newblock \bibinfo{title}{Muon: an optimizer for hidden layers in neural networks}.
\newblock \bibinfo{howpublished}{\href{https://kellerjordan.github.io/posts/muon/}{https://kellerjordan.github.io/\allowbreak posts/muon/}} (\bibinfo{year}{2024}).

\bibitem{dpa3density2026}
\bibinfo{author}{Liu, Y.} \emph{et~al.}
\newblock \bibinfo{title}{Learning electron density with virtual atoms for transferable atomistic representations}.
\newblock \bibinfo{howpublished}{Preprint at \href{https://arxiv.org/abs/2610.14521}{https://arxiv.org/abs/2610.14521}} (\bibinfo{year}{2026}).

\bibitem{elsborg2025electra}
\bibinfo{author}{Elsborg, J.}, \bibinfo{author}{Thiede, L.}, \bibinfo{author}{Aspuru-Guzik, A.}, \bibinfo{author}{Vegge, T.} \& \bibinfo{author}{Bhowmik, A.}
\newblock \bibinfo{title}{{ELECTRA}: a {C}artesian network for {3D} charge density prediction with floating orbitals}.
\newblock In \emph{\bibinfo{booktitle}{Advances in Neural Information Processing Systems}}, vol.~\bibinfo{volume}{38}, \bibinfo{pages}{31897--31926} (\bibinfo{publisher}{Curran Associates}, \bibinfo{year}{2025}).

\bibitem{peedp2026}
\bibinfo{author}{Zhou, J.}, \bibinfo{author}{Yu, Y.}, \bibinfo{author}{Liu, X.} \& \bibinfo{author}{Liu, C.}
\newblock \bibinfo{title}{Explicit electric potential-embedded machine learning framework: a unified description from atomic to electronic scales}.
\newblock \bibinfo{howpublished}{Preprint at \href{https://arxiv.org/abs/2604.07322}{https://arxiv.org/abs/2604.07322}} (\bibinfo{year}{2026}).

\bibitem{orbflow2026}
\bibinfo{author}{Liang, C.}, \bibinfo{author}{Wang, C.}, \bibinfo{author}{Lin, Y.}, \bibinfo{author}{Qian, X.} \& \bibinfo{author}{Ji, S.}
\newblock \bibinfo{title}{Equivariant flow matching for electron density prediction}.
\newblock \bibinfo{howpublished}{Preprint at \href{https://arxiv.org/abs/2610.02651}{https://arxiv.org/abs/2610.02651}} (\bibinfo{year}{2026}).

\end{thebibliography}

\subsection{Acknowledgements}

This work was supported by a KIAS Individual Grant (AP110201) via the Center for Artificial Intelligence and
Natural Sciences at Korea Institute for Advanced Study.

\subsection{Author contributions}

J.W. conceived the study, developed the model, carried out all training runs and analyses, and wrote the
manuscript.

\subsection{Competing interests}

The author declares no competing interests.

\clearpage
\setcounter{figure}{0}
\setcounter{table}{0}
\renewcommand{\figurename}{Extended Data Fig.}
\renewcommand{\tablename}{Extended Data Table}
\renewcommand{\theHfigure}{ED.\arabic{figure}}
\renewcommand{\theHtable}{ED.\arabic{table}}

\section{Extended Data}

\begin{figure}[h!]
\centering
\includegraphics[width=0.62\textwidth]{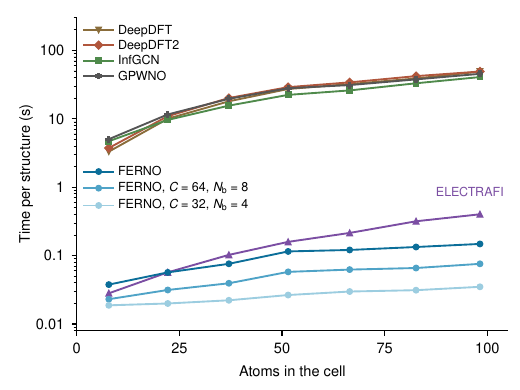}
\caption{\textbf{Inference time against the number of atoms.} Time per structure of the MP-Mixed test set, from the atomic structure to the density on the grid of the DFT
calculation, on one H200 GPU. Lines: medians in bins of 15 atoms. FERNO (the main model
and two smaller sizes) runs at $h = 0.1$~\AA. DeepDFT, DeepDFT2, InfGCN and GPWNO are timed with untrained weights (Methods).}
\label{ed:time}

\end{figure}

\begin{figure}[h!]
\centering
\includegraphics[width=\textwidth]{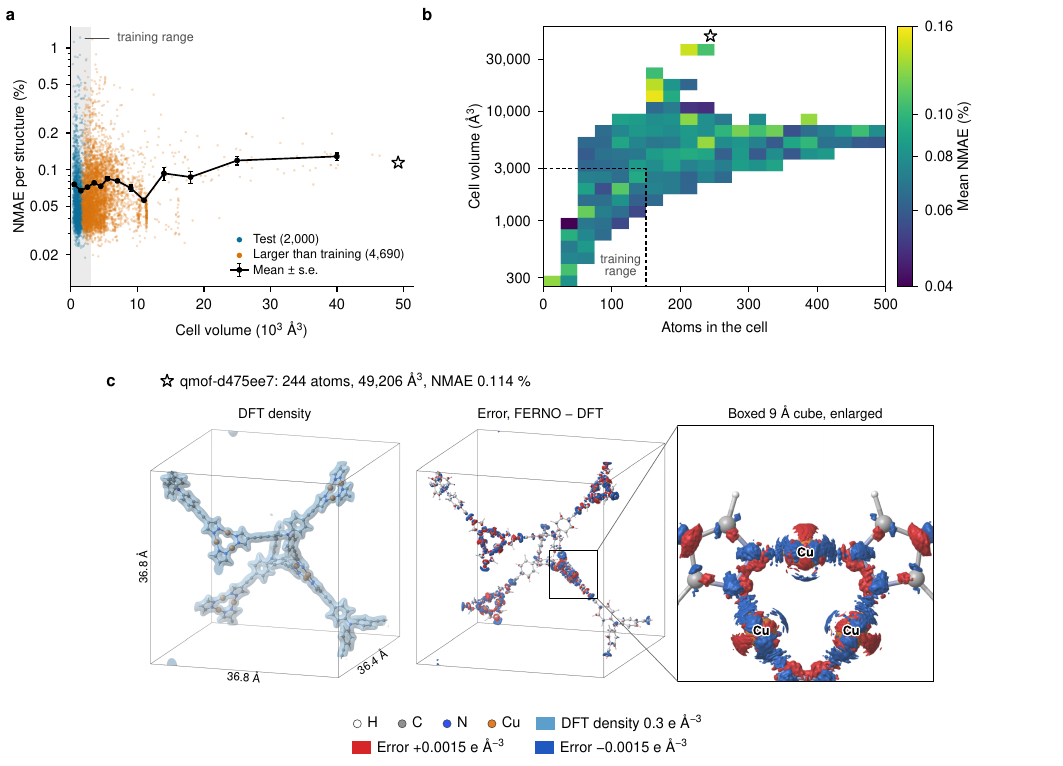}
\caption{\textbf{Error of FERNO on cells far larger than the training range.} The model of Fig.~\ref{fig:size}.
\textbf{a}, NMAE per structure against the cell volume. Orange: structures above at least one of the two training limits. Black:
mean $\pm$ standard error of all structures in volume bins.
\textbf{b}, Mean NMAE in bins of atom number and volume with at least five structures.
\textbf{c}, DFT density and error of the prediction for the cell of largest volume (star in \textbf{a} and \textbf{b}), with the cube
around the largest error enlarged.}
\label{ed:qmof}

\end{figure}

\begin{figure}[p]
\centering
\includegraphics[width=\textwidth]{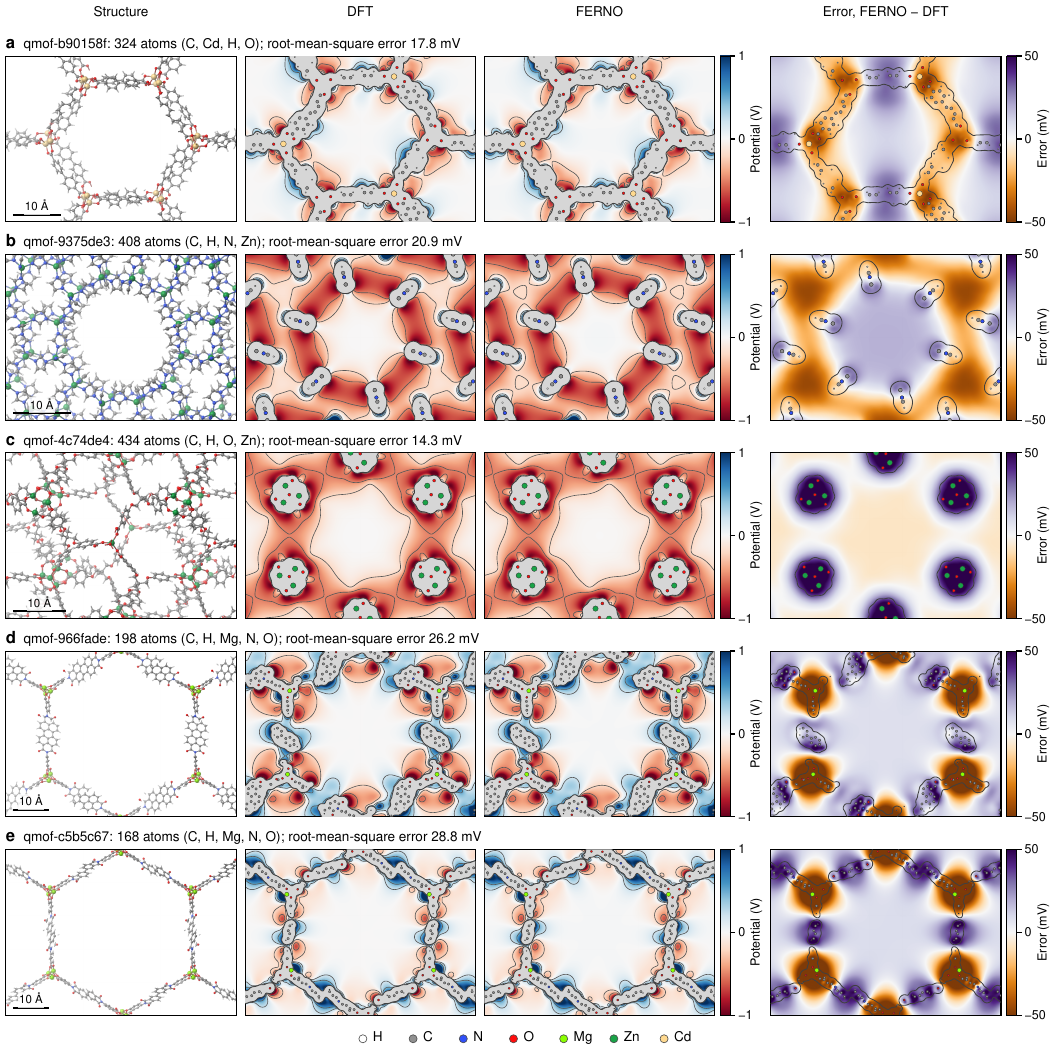}
\caption{\textbf{Electrostatic potential of five cells larger than the training range.} The model of Fig.~\ref{fig:size}. Each
row shows a section through the center of a pore. From left to right: structure, viewed along the normal to the section; electrostatic potential on the section,
from the DFT density and from the prediction, relative to the DFT value at the center of the pore; and their difference. Gray, or outlined in the error maps:
framework (density above 0.02~\eA). Dots: atoms within 1.2~\AA{} of the section. Contour lines: $\pm 0.2$ and $\pm 0.5$~V. In \textbf{c}--\textbf{e}, the error exceeds the
color scale near the metal atoms (at most 124~mV on these sections). The structures were chosen by eye from 36 larger cells
with large pores and a root-mean-square error below 60~mV; 93\pct{} of all larger cells have an error below this value.}
\label{ed:pore}

\end{figure}

\clearpage
\begin{table}[t!]
\caption{\textbf{Data sets.} Calculations as published or as read from the files of the set. Species
(an element with its number of valence electrons) in parentheses where their number differs from that of the elements. Training grid: spacing $h$, or the stored grid of the DFT calculation.}
\label{edtab:data}
\centering
\scriptsize
\setlength{\tabcolsep}{3pt}
\renewcommand{\arraystretch}{1.25}
\begin{tabularx}{\textwidth}{@{}>{\raggedright\arraybackslash}p{17mm}>{\raggedright\arraybackslash}p{29mm}%
>{\raggedright\arraybackslash}p{31mm}>{\raggedright\arraybackslash}X>{\raggedright\arraybackslash}p{15mm}%
>{\raggedright\arraybackslash}p{19mm}@{}}
\toprule
Set & Source and split & Calculation & Train / validation / test used & Elements (species) & Training grid \\
\midrule
MP-Mixed & Materials Project\cite{jain2013mp,shen2022mpchg}; split of GPWNO\cite{kim2024gpwno} &
  VASP PAW, PBE or PBE+$U$, 520~eV, spin-polarized & 13,991 / 1,049 / 1,050 & 86 & $h = 0.1$~\AA \\
MP-Full & Materials Project; split of ChargE3Net\cite{koker2024charge3net} &
  as MP-Mixed & 105,779 / 511 / 1,993 & 89 & $h = 0.1$~\AA \\
Cubic & Wang et al.\cite{wang2022cubic}; split of ELECTRAFI\cite{elsborg2026electrafi} &
  VASP PAW, no $+U$ & 14,179 / 983 / 986 & 84 (85) & $h = 0.1$~\AA, at most 6.5~M points \\
QM9 & J{\o}rgensen and Bhowmik\cite{jorgensen2022data_qm9}; split of
  the data record &
  VASP PAW, PBE, 400~eV, not spin-polarized & 123,834 / 50 / 10,000 & 5 & stored grid \\
QMOF & QMOF database\cite{rosen2021qmof,rosen2022qmof}; our split by cell size &
  VASP PAW, PBE-D3(BJ), 520~eV & 11,208 / 500 / 2,000 (+ 4,690 larger cells, test only) & 79 & $h = 0.1$~\AA \\
ECD-HSE06 & ECD\cite{chen2025ecd}; split of its benchmark &
  VASP PAW, HSE06\textsuperscript{a}, 520~eV & 5,646 / 500 / 1,000 & 94 (100) & $h = 0.1$~\AA \\
EC & J{\o}rgensen and Bhowmik\cite{jorgensen2022data_ec}; split of DeepDFT &
  VASP PAW, PBE, 400~eV, not spin-polarized & 7,330 / 50 / 4,000 & 3 & stored grid \\
NMC & J{\o}rgensen and Bhowmik\cite{jorgensen2022data_nmc}; split of DeepDFT &
  VASP PAW, PBE, 400~eV, not spin-polarized & 1,450 / 50 / 500 & 5 & stored grid \\
MD molecules (6) & Bogojeski et al.\cite{bogojeski2020} / Brockherde et al.\cite{brockherde2017}; their training
  and test sets &
  Quantum ESPRESSO\cite{giannozzi2009qe}, PBE, box of 20~bohr &
  ethanol 1,002 / 1,000; benzene 1,001 / 500; phenol 1,001 / 1,200; resorcinol 1,004 / 1,000; ethane 2,000 / 201;
  malonaldehyde 2,000 / 400 (train / test) & 2--3 & stored grid (0.212~\AA) \\
Focassio et al. (4 systems) & Zenodo record 7922012 of the paper\cite{focassio2023} &
  VASP PAW, PBE, 600~eV & 10--30 training frames per system (test frames: Supplementary Note~2) & 1--2 & $h = 0.1$~\AA \\
EAC-Net (4 systems) & Zenodo record 19563670 of the paper\cite{eacnet2025} &
  VASP PAW, PBE (water: SCAN) & 10--16 training frames per system (test frames: Supplementary Note~2) & 1--2 & $h = 0.1$~\AA \\
\bottomrule
\end{tabularx}

\vspace{3pt}
\raggedright\textsuperscript{a}The released files appear to contain PBE(+$U$) densities (Supplementary Note~2).

\end{table}

\begin{table}[t!]
\caption{\textbf{Properties derived from the electron density.} Errors with respect to the DFT density, averaged over
the structures: root-mean-square error of the electrostatic potential (median in parentheses), absolute error of the Hartree energy,
Coulomb self-energy of the density error, mean absolute error of the Hirshfeld charges and length of the error vector of the dipole moment.
Subsets: structures on which a published model was evaluated as well (Methods). Bold: lowest value on the same structures; ``--'': not evaluated.}
\label{edtab:prop}
\centering
\footnotesize
\begin{threeparttable}
\setlength{\tabcolsep}{4pt}
\begin{tabular}{@{}lrlrrrrrr@{}}
\toprule
Test set & Structures & Density & \shortstack[r]{NMAE\\(\%)} & \shortstack[r]{Electrostatic\\potential\\(mV)} &
\shortstack[r]{Hartree\\energy\\(meV/atom)} & \shortstack[r]{Self-energy\\(meV/atom)} & \shortstack[r]{Charges\\($e$)} & \shortstack[r]{Dipole\\(D)}\tn{b} \\
\midrule
MP-Full & 1,993 & FERNO & \textbf{0.242} & \textbf{50.0} (32.1) & \textbf{116} & \textbf{1.70} & \textbf{0.0033} & -- \\
        &       & Initial density & 3.91 & 666 (641) & 2,686 & 113 & 0.079 & -- \\
\addlinespace
MP-Full, subset & 500 & FERNO & \textbf{0.243} & \textbf{49.8} (29.5) & \textbf{108} & \textbf{1.87} & \textbf{0.0033} & -- \\
        &       & ChargE3Net\cite{koker2024charge3net}\tn{a} & 0.528 & 112 (81.1) & 377 & 4.59 & 0.0097 & -- \\
        &       & Initial density & 4.03 & 668 (648) & 2,708 & 112 & 0.079 & -- \\
\addlinespace
QM9     & 10,000 & FERNO & \textbf{0.049} & \textbf{2.20} (1.84) & \textbf{3.50} & \textbf{0.0021} & \textbf{0.00015} & \textbf{0.015} \\
        &       & Initial density & 9.21 & 565 (545) & 1,517 & 155 & 0.069 & 3.01 \\
\addlinespace
QM9, subset & 726 & FERNO & \textbf{0.049} & \textbf{2.21} (1.81) & \textbf{3.24} & \textbf{0.0019} & \textbf{0.00015} & \textbf{0.015} \\
        &       & BOA\cite{boa2026}\tn{a} & 0.134 & 12.3 (10.6) & 20.6 & 0.036 & 0.00091 & 0.084 \\
        &       & Initial density & 9.21 & 563 (541) & 1,515 & 155 & 0.069 & 3.01 \\
\addlinespace
QMOF    & 2,000 & FERNO & \textbf{0.073} & \textbf{19.0} (12.2) & \textbf{15.3} & \textbf{0.095} & \textbf{0.00072} & -- \\
        &       & Initial density & 7.69 & 823 (812) & 1,496 & 161 & 0.064 & -- \\
\addlinespace
QMOF, larger cells & 4,690 & FERNO & \textbf{0.075} & \textbf{25.3} (16.7) & \textbf{28.6} & \textbf{0.088} & \textbf{0.00081} & -- \\
        &       & Initial density & 8.00 & 706 (727) & 1,950 & 163 & 0.060 & -- \\
\bottomrule
\end{tabular}
\begin{tablenotes}[para,flushleft]
\footnotesize
\textsuperscript{a}The predicted density does not integrate exactly to the electron number (mean absolute deviation: ChargE3Net, 0.08~$e$ per
cell; BOA, 0.01~$e$ per molecule).
\textsuperscript{b}From the density in one cell (Supplementary Note~6); not the dipole moment of the original QM9 data set.
\end{tablenotes}
\end{threeparttable}

\end{table}

\end{document}

\maketitle

{\small Tables, figures, Extended Data items and Methods cited without ``Supplementary'' are those of the main text.\par}

\section*{Contents}

{\small
\begin{tabularx}{\textwidth}{@{}lX@{}}
\snote{1} & Band limits and grid spacing \dotfill\ p.~\pageref{sn:band} \\
\snote{2} & Data sets \dotfill\ p.~\pageref{sn:data} \\
\snote{3} & Cell, grid and resampling \dotfill\ p.~\pageref{sn:grid} \\
\snote{4} & Initial density \dotfill\ p.~\pageref{sn:rho0} \\
\snote{5} & Published values and inference times \dotfill\ p.~\pageref{sn:published} \\
\snote{6} & Derived properties and CO$_2$ adsorption \dotfill\ p.~\pageref{sn:co2} \\
\stab{st:train} & Training settings \dotfill\ p.~\pageref{st:train} \\
\stab{st:size} & Model size \dotfill\ p.~\pageref{st:size} \\
\stab{st:resample} & Error of the resampling against the grid spacing \dotfill\ p.~\pageref{st:resample} \\
\stab{st:ueff} & Values of the $\Ueff$ input \dotfill\ p.~\pageref{st:ueff} \\
\stab{st:arch} & Architecture \dotfill\ p.~\pageref{st:arch} \\
\stab{st:published} & Published test errors \dotfill\ p.~\pageref{st:published} \\
Supplementary References & \dotfill\ p.~\pageref{sec:sref} \\
\end{tabularx}}

\section{Supplementary Note 1: Band limits and grid spacing}
\label{sn:band}

\paragraph{Band limits} The kernel, the atom field and the densities have different limits in reciprocal space, none of which is set by the grid.
The kernel acts on wavevectors up to 12.2~\AA$^{-1}$ ($\kmax = 11.7$~\AA$^{-1}$, that is 520~eV, and the tail of the last Gaussian), which a grid of
$h \le 0.257$~\AA{} represents. The radial functions of the atom field reach 15.7~\AA$^{-1}$ ($h \le 0.200$~\AA). For $h \le 0.2$~\AA, the kernel and the atom field
are thus the same functions on any grid. Components of the output above the cutoff of the kernel come from the initial density, the atom field and the pointwise layers.

The reference density needs a finer grid. Its main part, the square of orbitals with a cutoff of 520~eV, has components up to $2\kmax = 23.4$~\AA$^{-1}$
($h \le 0.134$~\AA). What lies above, for example from the PAW compensation charges, is small (\stab{st:resample}), and so is what the grid of 0.1~\AA{} cuts from the initial density:
at $\pi / h$, the Fourier transforms of its sharpest functions (exponent 32.1~\AA$^{-2}$) have fallen to at most 0.3\pct{} of their maximum. This agrees with Fig.~1c: the error of
FERNO is constant for $h \le 0.125$~\AA{} and rises from 0.32\pct{} to 0.34\pct{} at 0.15~\AA{} and to 0.43\pct{} at 0.2~\AA. The error of resampling the
reference density to these grids is 0.04\pct{} and 0.15\pct{} (\stab{st:resample}).

\paragraph{Training on a coarser grid} The MP-Mixed models of Table~2 were trained at 0.15~\AA. For a model with $C = 64$ and $\Nb = 4$, this spacing gave the same validation
error as one of about 0.1~\AA, in less than half the training time.

\section{Supplementary Note 2: Data sets}
\label{sn:data}

All reference densities are valence densities of published calculations. The grid, the lattice and the positions are read from the density files, and every density used integrates to the
number of valence electrons of the atoms. Structures were left out only where a file or record is missing or defective and, in
Cubic, where a pseudopotential could not be identified. The lists of the structures used are part of the released data (Data availability).

\paragraph{MP-Mixed} The benchmark of GPWNO\cite{kim2024gpwno}: 14,000 training, 1,050 validation and 1,050 test
materials of the Materials Project\cite{jain2013mp,shen2022mpchg}, 2,000~/ 150~/ 150 from each of the seven crystal systems. The split lists materials, not calculations.
For each material, we take, from the database release of November 2023, the most recently updated static calculation (PBE or PBE+$U$) with a stored electron density. PBE+$U$ calculations make up 24.6\pct{} of the training set. The total density is used, and the numbers of valence electrons of the 86 elements
follow from the integrals of the densities. Ten materials (9 training, 1 validation) have no usable file, which leaves 13,991~/ 1,049~/ 1,050.

\paragraph{MP-Full} The materials and the split of ChargE3Net\cite{koker2024charge3net} (106,171~/ 512~/ 2,000).
The files used by ChargE3Net are not distributed, and about 28\pct{} of them are no longer available from the Materials Project. For each material, we take the
calculation that the Materials Project served at the time of our download (27 and 28 October 2026; 104,051 materials) or, if it has no stored density, the newest static
calculation that has one (2,960). For materials that the Materials Project no longer lists, we take the calculation used by ChargE3Net (1,272). The other 400 materials (0.37\pct) have no
usable density, which leaves 105,779~/ 511~/ 1,993. All calculations are spin-polarized, with a cutoff of 520~eV.

\paragraph{Cubic} The cubic crystals of Wang et al.\cite{wang2022cubic} (17,418 materials; VASP, PAW, no $+U$)
with the split that ELECTRAFI\cite{elsborg2026electrafi} uses for 16,421 of them (14,421~/ 1,000~/ 1,000). A structure is used if all numbers in its file are readable, the density integrates to the
number of valence electrons (within 0.01), the element labels fit the density around the atoms and the density has the space-group symmetry of the structure (found by spglib\cite{togo2024spglib}).
This leaves 14,179~/ 983~/ 986. Tungsten occurs with 12 and, in 66 materials, with 6 valence electrons; these
are two species.

\paragraph{QM9} The densities of J{\o}rgensen and Bhowmik\cite{jorgensen2022data_qm9,jorgensen2022equivariant}
for the molecules of QM9\cite{ramakrishnan2014qm9} (VASP, PAW, PBE, 400~eV, $\Gamma$ point, not spin-polarized), each in an orthorhombic box, on their stored grids (spacing 0.087
to 0.105~\AA). The split is that of the data record (123,835~/ 50~/ 10,000 molecules)\cite{jorgensen2022data_qm9}. Its lists hold the numbers 0 to 133,884, while the files are numbered 1 to 133,885. We take
each number as that of a file; number 0, a training entry, has no file, so 123,834 training molecules are used. ChargE3Net\cite{koker2024charge3net} and BOA\cite{boa2026} take the numbers as positions in the sorted list of files. Their test set is
therefore another set of 10,000 molecules of the same data; 726 molecules are in both.

\paragraph{QMOF} The densities of the QMOF database\cite{rosen2021qmof,rosen2022qmof} (VASP, PAW, PBE-D3(BJ)\cite{grimme2010d3,grimme2011bj},
520~eV). Files exist for 18,400 of its 20,372 structures; two of them have no entry in the table of the database, which leaves 18,398 (79 elements, 17 to 500 atoms). The total density is used. The numbers of valence electrons follow from the integrals of the densities and agree with the pseudopotential names listed by the database. For 16 elements, they differ from those of
the Materials Project calculations (for example Cu, Ni and Fe), so each of these elements has two species in FERNO-Uni.

\emph{Size split.} The 13,708 structures with at most 150 atoms and at most 3,000~\AA$^3$ form the pool. The other 4,690 are the larger cells, used for testing only (up to
500 atoms and 49,206~\AA$^3$). Structures of the pool that share the reference code of the Cambridge Structural Database\cite{groom2016csd}, the MOFid key\cite{bucior2019mofid} or the reduced formula form
a group (12,369 groups), and a group is never divided. Groups with an element that is present in fewer than five structures of the pool (Be, Hf, Ir, Nb, Np, Pu, Tc) go to the training set. The
validation (500) and test (2,000) structures are then drawn at random as whole groups, with the same share of structures from groups of two or more as in the pool. The remaining 11,208 are the training set, which contains every element of the other sets. The
larger cells are primitive cells (checked with spglib\cite{togo2024spglib}), not supercells of small ones; 360 of them share one of the three identifiers with a structure of the pool.

\paragraph{ECD-HSE06} The files that the ECD database\cite{chen2025ecd} releases under this name, with the split
of its benchmark (5,647~/ 500~/ 1,000; crystals of 1 to 20 atoms and 1 to 3 elements, 94 elements in total; 520~eV). One training file contains no data, which leaves 5,646~/ 500~/ 1,000.
These files appear to contain the PBE(+$U$) densities from which the HSE06\cite{heyd2003hse,krukau2006hse06} step of the database, a band-gap calculation, starts: in the output files that the benchmark
publishes for 19 materials, this step writes no density (8) or keeps it fixed (11). For the 4,588 materials whose PBE file of the same database has the same grid and geometry, the two files differ by a
median of 0.048\pct, and most of the larger differences come with a different magnetization. The published values of Table~1 are for the same files. Six elements occur with two numbers of valence electrons, so species
are $(Z, \Zval)$. The public workflow of the database applies $+U$ to 34 elements, regardless of the other elements in the structure (\stab{st:ueff}); the density files do not record $U$, so we assume this rule for all of them.

\paragraph{EC and NMC} The sets of J{\o}rgensen and Bhowmik\cite{jorgensen2022data_ec,jorgensen2022data_nmc,jorgensen2022equivariant} (VASP, PAW, PBE, 400~eV) with their splits and
stored grids; all files are used. EC: eight ethylene carbonate molecules in a periodic cell (80 atoms), frames of a molecular dynamics run at 3,000~K (7,330~/ 50~/ 4,000). NMC: a $2 \times 2 \times 1$ supercell of
the layered oxide Li$_x$(Ni,Mn,Co)O$_2$ (36 to 48 atoms) with random numbers and positions of Ni, Mn and Co and random lithium vacancies, relaxed (1,450~/ 50~/ 500).

\paragraph{MD molecules} The six molecules of Bogojeski et al.\cite{bogojeski2020} (benzene, ethanol, phenol,
resorcinol) and Brockherde et al.\cite{brockherde2017} (ethane, malonaldehyde): PBE densities computed with Quantum ESPRESSO\cite{giannozzi2009qe} in a cubic box of 20~bohr and
published as $50^3$ Fourier coefficients, which we read on the $50^3$ grid ($h = 0.212$~\AA). The training and test sets are the whole published ones (Extended Data Table~1); there is no
validation set. The densities are scaled by 0.512, so that they integrate to the number of valence electrons (H 1, C 4, O 6); the NMAE does not depend on this factor.

\paragraph{Small sets} The sets of Focassio et al.\cite{focassio2023} (VASP, PAW, PBE, 600~eV; training / test
frames): benzene 30~/ 30, aluminum (32 atoms) 10~/ 10, molybdenum (54 atoms) 10~/ 10 and single-layer MoS$_2$,
where the training frames are of the 1H and 1T phases (10 each, 27 atoms) and the test frames of the 1T$'$ phase
(10, 48 atoms). The benchmark of EAC-Net\cite{eacnet2025} (VASP, PAW, PBE; training / validation / test frames): Al--Mg alloy
(108 atoms) 16~/ 2~/ 2, an Al(100) slab (72 atoms) 10~/ 2~/ 3, amorphous silicon (64 atoms) 16~/ 1~/ 4 and liquid
water (64 molecules; computed with the SCAN functional\cite{sun2015scan}) 12~/ 2~/ 5. All frames are used as published.

\paragraph{Systems of the zero-shot and few-shot tests} The twelve systems of Fig.~4c--f come from data sets other than MP-Full, QM9 and QMOF.
\emph{Related structures in the training sets.} By composition, MP-Full has structures of Al, Mo, Si, MoS$_2$ and H$_2$O, compounds of Al and Mg and oxides of Li, Ni, Mn and
Co, among them face-centered cubic Al, body-centered cubic Mo, Si in the diamond structure and 2H-MoS$_2$. QM9 has the molecules of water, ethanol and ethylene carbonate, but not malonaldehyde, and benzene is in its test set only. QMOF
has none of these compositions.
\emph{Subsets.} For EC and NMC, we use the reduced training sets published with DeepDFT2\cite{jorgensen2022equivariant} (EC: 30, 120, 500 and 2,000; NMC: 30, 50, 100, 200, 400 and 800), and
their subsets of 1, 4 and 16 structures are drawn from the 30. For NMC, the first structure that contains all five elements is moved to the front of the order, so every subset contains all five. The training
frames of MoS$_2$ are of two phases (1H and 1T): its subsets of 4 and 20 frames hold equal numbers of both, and the single frame is 1T.
\emph{Fine-tuning.} The learning rates were chosen on eight subsets, with validation structures or, for systems without them, training frames outside the subset. The $\Ueff$ input
is zero. For Mn with seven valence electrons (NMC), the rows of the species table start from those of the model's Mn with 13, and for the Mg of the Al--Mg alloy from those of the model's Mg.

\paragraph{Reference densities close to the nucleus} The stored densities of a species can differ between data sets. For Rh, the mean densities around the atoms in QMOF and MP-Full
differ within 0.8~\AA{} of the nucleus by 6.6\pct{} of the electrons there. Of the 8,521 Rh atoms in the training sets, only 52 are in QMOF, and on the Rh atoms of QMOF, FERNO-Uni predicts the
density of MP-Full: the mean density within 0.1~\AA{} of the nucleus is 9.6~\eA{} in QMOF, 12.6~\eA{} in MP-Full and 12.5~\eA{} in the prediction. For Sm, Y, Ru, Zr, Ce and Ge, the difference is 0.7 to 5.2\pct, and the
predicted density is again closer to that of MP-Full. For Mg, the density within 0.1~\AA{} of the nucleus is 15.0~\eA{} in the Al--Mg alloy and 18.2~\eA{} in MP-Full.

\section{Supplementary Note 3: Cell, grid and resampling}
\label{sn:grid}

\paragraph{Cell} For the crystal sets (MP-Mixed, MP-Full, Cubic, QMOF, ECD-HSE06), every structure is rewritten in
the Niggli-reduced basis of its stored lattice\cite{krivy1976niggli}, an integer change of basis with determinant
$\pm 1$, and then rotated so that $\va_1$ lies along $x$ and $\va_2$ in the $xy$ plane. Both steps are exact for
the density, because the Fourier coefficients of the stored cell are those of the new cell with relabeled indices.

\paragraph{Grid} The grid of the model has $N_i$ points along $\va_i$, with $N_i$ the smallest even integer not
below $|\va_i| / h$ and $h = 0.1$~\AA. The reference density is brought to this grid by keeping the Fourier
coefficients that the grid represents and dropping the others. The coefficient at $\vG = 0$ is kept, so the
electron number does not change. For Cubic, a structure whose grid at 0.1~\AA{} would exceed
6.5 million points is trained on the finest grid below this limit. The small sets are brought to the cell and the
grid at 0.1~\AA{} in the same way (error of the resampling at most 0.02\pct{} for their systems).

\paragraph{Evaluation} A prediction is transferred to the stored cell and grid by padding its Fourier coefficients with zeros and inverting the change of cell, and is compared
there with the stored density. What the model cannot represent on its grid is thus counted as error.

\paragraph{Error of the resampling} \stab{st:resample} gives this part of the error alone: the reference density of every test structure is transferred to the grid of spacing $h$ and back, without a model. At
$h = 0.1$~\AA, the error is 12 (QMOF) to 85 (ECD-HSE06) times lower than that of the model.

\section{Supplementary Note 4: Initial density}
\label{sn:rho0}

\paragraph{Form} The initial density is a sum of spherical densities, one per atom, with periodic images
(Methods). The density of a species is
\begin{equation}
\rho_s(r) = S(r) \sum_{k=1}^{37} \gamma_{s,k}\, \chi_k(r), \qquad \gamma_{s,k} \ge 0, \qquad
\int \rho_s\, \mathrm{d}\vr = \Zval(s),
\end{equation}
where the $\chi_k$ are 36 functions $r^{2p} e^{-\alpha r^2}$ ($p = 0, 1, 2$; twelve exponents $\alpha$ in geometric progression
from 0.6 to 32.1~\AA$^{-2}$) and one function $\exp(-\zeta\sqrt{r^2 + \epsilon^2})$ with $\epsilon = 0.25$~\AA{}
and $\zeta = 2\sqrt{2I}$ from the first ionization energy $I$ of the element (in atomic units). $S$ is 1 up to 3.4~\AA{} and 0 beyond 4.0~\AA; in between,
$S = 1 - \tau^3 (10 - 15\tau + 6\tau^2)$ with $\tau = (r^2 - 3.4^2)/(4.0^2 - 3.4^2)$ ($r$ in \AA). The cutoff $\fc$ of the atom field is the
same polynomial in $\tau = (r - 1.7)/0.3$. The two constraints hold by construction: the coefficients are
$\gamma_{s,k} = \Zval(s)\, \mathrm{softmax}(\boldsymbol{\theta}_s)_k / \int S \chi_k\, \mathrm{d}\vr$.

\paragraph{Fit} The parameters $\boldsymbol{\theta}$ are fitted to the training densities of each model by minimizing the mean NMAE of $\rz$ on 10,000 random grid points per
structure (1,400 for MP-Full and FERNO-Uni), with Adam\cite{kingma2015adam} (learning rate 0.03 with a cosine decay, 16 structures per update, 57,000 updates). The fit uses the whole training set, except for
QM9 (14,000 molecules). Each MD molecule has its own fit, and FERNO-Uni has one fit for its 105 species. A model trained on a subset (Fig.~4c--f) has a fit on that subset; a fine-tuned model keeps the fit of FERNO-Uni, except for two species (Methods).

\paragraph{Error} The NMAE of $\rz$ on the test sets is between 2.61\pct{} (Cubic) and 10.25\pct{} (ethanol) (\stab{st:published}; QMOF: Extended Data Table~2). The model lowers it by factors of
7 (ECD-HSE06) to 300 (EC). The shared fit of FERNO-Uni is close to the fits of the single sets: 4.00\pct{} compared with 3.91\pct{} on MP-Full, 9.33\pct{} with 9.21\pct{} on QM9 and 7.90\pct{} with 7.69\pct{} on QMOF.

\paragraph{Negative values} Close to the nuclei, the valence density of a PAW calculation can be negative. This is the case for 48\pct{} of the MP-Mixed structures; the negative part integrates to a median of 0.02\pct{} of the electrons. A
non-negative $\rz$ cannot reproduce it, but this accounts for less than one hundredth of its NMAE.

\section{Supplementary Note 5: Published values and inference times}
\label{sn:published}

\paragraph{Published values} \stab{st:published} lists the test errors that we found published for the benchmarks of Table~1; our split of QMOF is new and has no published values. The models are grouped by how they
produce the density. InfGCN\cite{cheng2023infgcn} is listed with the basis models, because its density is an expansion in atom-centered functions, and GPWNO\cite{kim2024gpwno} with the neural operators, because one of
its two branches applies Fourier layers to a field on a grid of the cell. The values are not all measured in the same way; the exceptions are given in the notes of the table and below.

\emph{Grid points.} InfGCN, GPWNO and the PaddleMaterials implementation\cite{paddlematerials2026} leave out the grid points where the reference density is not positive.
DeepDFT\cite{jorgensen2020deepdft,jorgensen2022equivariant}, ChargE3Net\cite{koker2024charge3net}, BOA\cite{boa2026} and ELECTRAFI\cite{elsborg2026electrafi} state that they use the full grid, as we do.

\emph{Test structures.} ChargE3Net and BOA read the split of QM9 in another way, so their 10,000 test molecules differ from ours (\snote{2}). InfGCN, GPWNO and E3STO\cite{e3sto2024} report the error on the last 1,600 of the
10,000 test molecules. These values are not listed; for InfGCN, the table has the value on the whole test set, scored by the authors of SCDP\cite{fu2024scdp}. ELECTRAFI reports MP-Full on a split of its own.

\emph{Training.} The values of DeepDFT and DeepDFT2 on MP-Full, MP-Mixed, Cubic and the MD molecules come from retraining by the authors of later models.

\emph{Reference data.} Other sets of densities exist for the QM9 molecules. The values listed are for the densities of J{\o}rgensen and Bhowmik.

\paragraph{Published values of Fig.~4c--f} For EC and NMC, the learning curves of
DeepDFT2\cite{jorgensen2022equivariant}, taken from the plotted points of its figure; for the systems of Focassio
et al.\cite{focassio2023}, the NMAE that we computed from the predicted densities released with that work; for
those of EAC-Net\cite{eacnet2025}, the values given in its text (below 0.2\pct{} for the Al--Mg alloy, about 0.8\pct{}
for amorphous silicon and, for water, 0.21\pct, the lowest value of its ablation study); for the MD molecules, the
values of BOA\cite{boa2026} (Table~1 of the main text).

\paragraph{Inference times} All times are for one structure at a time. FERNO (the pointwise part of every block) and ELECTRAFI are compiled and the other published models are not; the compilation time is not counted.
The code of the GPWNO repository evaluates the grid in batches of 4,096 points, and InfGCN and GPWNO run the whole network again for every batch. DeepDFT and DeepDFT2 build the graphs of the grid points with six CPU processes within the measured time. The
times of Fig.~1e, Extended Data Fig.~1 and \stab{st:size} are measured once per structure and include the fast-Fourier-transform plans of its grid. The inference time of Fig.~1d includes these plans, the initial density and the atom field. A training update is timed for $h \ge 0.1$~\AA{} without activation checkpointing.

\section{Supplementary Note 6: Derived properties and CO$_2$ adsorption}
\label{sn:co2}

\paragraph{Grids} The properties of Extended Data Table~2 are evaluated on the stored grid; for the larger QMOF cells, the potential, the
energies and the charges are evaluated on the 0.1~\AA{} grid of the model. On the 2,000 test structures of QMOF, both grids give the same errors
(19.0~mV and 0.00072~$e$).

\paragraph{Hartree energy} With the error $\delta\rho = \rhat - \rho$ of the density, the error of the Hartree energy is the sum of a linear term (the
integral of $\delta\rho$ times the Hartree potential of the DFT density) and the self-energy $E_\mathrm{H}[\delta\rho]$. The linear term
dominates. In the total energy, the terms linear in $\delta\rho$ cancel at the ground state for a fixed number of
electrons, so the error of the Hartree energy is not an error of the total energy.

\paragraph{Hirshfeld charges} The valence densities of the free neutral atoms extend to 8~\AA{} and are computed with the atomic solver of
GPAW\cite{mortensen2024gpaw} (PBE, scalar relativistic, not spin-polarized). On the DFT densities of the 2,000 QMOF test structures, the charges agree with
the published ones\cite{rosen2021qmof}, obtained from the CM5 charges by removing the CM5 correction\cite{marenich2012cm5}, to 0.009~$e$ on
average (correlation coefficient 0.993). The absolute charges depend on the configuration chosen for the free atoms (the ground state; $4f^{n-1}5d^1 6s^2$ for trivalent lanthanides), which is the same for all models.

\paragraph{Published models} The densities of ChargE3Net and BOA are used as predicted, without rescaling to the electron number. The comparison with BOA\cite{boa2026} uses the 726 molecules that are test molecules of both models (Supplementary Note~2).

\paragraph{Dipole moments of QM9} The dipole moment is computed from the density in one cell, treated as an isolated molecule and cut at the middle of the empty
space along each axis, with the mean atomic position as the origin; the error is the length of the difference vector. The cells leave only 4~\AA{} between neighboring molecules, so this dipole moment serves only to compare densities. The
mean error of FERNO changes by less than 0.001~D when the cut is shifted by up to 0.5~\AA.

\paragraph{CO$_2$ in Zn$_2$(atz)$_2$(ox)} The geometry in QMOF is a DFT relaxation of the framework of the X-ray study\cite{vaidhyanathan2010co2}. The training set contains two
isomers of the same composition with narrower pores. The X-ray
structure is superimposed on it by a fit of the framework, and its CO$_2$ positions are used for the comparison only. For the next
molecule, the molecules on the filled sites are fixed and interact with it through TraPPE. The ions are Gaussian charges with a standard deviation of 0.3~\AA; values of 0.15 to 0.4~\AA{} give the same heat of adsorption. The Lennard-Jones terms are truncated without shift or tail correction; an insertion with a Lennard-Jones energy above
100~kJ~mol$^{-1}$ counts as an overlap with the framework.
In the X-ray structure at 173~K, the first site lies between the amine group and the oxalate, and the second next to a CO$_2$ on the first site.
The framework fit leaves a root-mean-square deviation of 0.10~\AA. The calculated C atoms are
0.20--0.30~\AA{} (first molecule) and 0.35--0.38~\AA{} (next molecule) from those of the X-ray structure. The DFT density
gives the same positions to within 0.02~\AA.

\paragraph{Heats of adsorption of test MOFs} We took every structure of the QMOF test set whose pores hold a sphere of 2~\AA{} radius between
the van der Waals surfaces of the atoms (radii of pymatgen\cite{ong2013pymatgen}), 390 of 2,000. The heats of adsorption calculated with the DFT density range from 12 to
50~kJ~mol$^{-1}$. The mean absolute deviation from these values is 0.084~kJ~mol$^{-1}$ with the predicted density (median 0.033, 95th
percentile 0.36, largest 2.2) and 3.2~kJ~mol$^{-1}$ with the initial density (median 2.6, 95th percentile 8.7, largest 17).

\paragraph{Comparison with RASPA3} RASPA3\cite{ran2024raspa3} takes point charges, not a potential, so the comparison uses the
published DDEC6 charges of QMOF\cite{rosen2021qmof} in both codes. The heat of adsorption of CO$_2$ in Zn$_2$(atz)$_2$(ox) at 298~K is 37.57~kJ~mol$^{-1}$ with our code and 37.54~kJ~mol$^{-1}$ with RASPA3
(standard error 0.02 each, four runs), and without charges 32.88 and 32.90~kJ~mol$^{-1}$ (0.01).

\paragraph{Role of the electrostatic potential} Without the electrostatic potential (a control only), the probability that the C atom of the first
molecule is within 1~\AA{} of its X-ray position is 11\pct, compared with 64\pct{} with the predicted and 65\pct{} with the DFT density
(from the Boltzmann factor of the interaction energy at 298~K, averaged over 120 orientations).

\FloatBarrier
\clearpage

\begin{table}[p]
\caption{\textbf{Training settings.} \textbf{a}, Settings shared by all models. \textbf{b}, Settings per model (FERNO, $C = 96$,
$\Nb = 12$). \textbf{c}, Settings of the models trained on $n$ structures of an unseen system (Fig.~4c--f). An epoch is one pass
over the training structures. Species: the key of the species table, either the element (119 rows, atomic numbers 0 to 118) or $(Z, \Zval)$, with the number of rows; for QMOF and the MD molecules, the two are equivalent. $\Ueff$: whether it is an input. The
models were trained on NVIDIA A40, A100, H100 and H200 GPUs.}
\label{st:train}
\centering
\footnotesize
\textbf{a}\hfill\mbox{}\\[2pt]
\begin{tabularx}{\textwidth}{@{}>{\raggedright\arraybackslash}p{36mm}>{\raggedright\arraybackslash}X@{}}
\toprule
Setting & Value \\
\midrule
Loss & $\sum|\rhat - \rho| / \sum\rho$ of the structure (the NMAE on the training grid) \\
Structures per update & 1, also in fine-tuning (training of FERNO-Uni: 3, one per GPU, mean gradient) \\
Optimizer & Muon\cite{jordan2024muon} (Nesterov momentum 0.95, 5 Newton--Schulz steps; step scaled by $0.2\sqrt{\max(\text{rows}, \text{columns})}$; the $J$ matrices $A_j$ of a block as one $C \times JC$ matrix) for the kernel weights
  and the MLP matrices; Adam\cite{kingma2015adam} ($\beta = 0.9, 0.99$) for all other parameters \\
Learning rate & 0.01 for both optimizers (FERNO-Uni: 0.03; fine-tuning: part \textbf{c}) \\
Schedule & linear warm-up over the first epoch (MP-Full, QM9, FERNO-Uni: the first third of an epoch), then
  cosine decay to zero; per update \\
Weight decay & 0.01, decoupled, on the Muon parameters; none on the others \\
Gradient clipping & none \\
Weight average & exponential moving average, decay $\min[0.999, (1+t)/(10+t)]$ at update $t$ (so that a short run
  is not averaged with its initial weights); all reported values use the average after the last update \\
Memory & activation checkpointing of the blocks (MP-Full, QM9, QMOF, FERNO-Uni: for grids above 0.9 million
  points only) \\
Seed & 0; every model trained once \\
\bottomrule
\end{tabularx}

\vspace{8pt}
\textbf{b}\hfill\mbox{}\\[2pt]
\setlength{\tabcolsep}{3.2pt}
\begin{tabularx}{\textwidth}{@{}>{\raggedright\arraybackslash}p{19mm}rrr>{\raggedright\arraybackslash}X%
>{\raggedright\arraybackslash}p{19mm}cr@{}}
\toprule
Training set & Structures & Epochs & Updates & Training grid & Species & $\Ueff$ & Parameters \\
\midrule
MP-Mixed & 13,991 & 50 & 699,550 & $h = 0.1$~\AA & element & yes & 8,089,025 \\
MP-Full & 105,779 & 30 & 3,173,400\tn{a} & $h = 0.1$~\AA & element & yes & 8,089,025 \\
Cubic & 14,179 & 50 & 708,950 & $h = 0.1$~\AA, at most 6.5~M points & $(Z, \Zval)$, 85 & no & 8,064,545 \\
QM9 & 123,834 & 30 & 3,715,020 & stored & element & no & 8,069,985 \\
QMOF & 11,208 & 30 & 336,240 & $h = 0.1$~\AA & $(Z, \Zval)$, 79 & no & 8,063,585 \\
ECD-HSE06 & 5,646 & 50 & 282,300 & $h = 0.1$~\AA & $(Z, \Zval)$, 125\tn{b} & yes & 8,090,945 \\
EC & 7,330 & 50 & 366,500 & stored & element & no & 8,069,985 \\
NMC & 1,450 & 100 & 145,000 & stored & element & no & 8,069,985 \\
MD: ethanol & 1,002 & 100 & 100,200 & stored (0.212~\AA) & $(Z, \Zval)$, 3 & no & 8,051,425 \\
MD: other five & 1,001--2,000 & 100 & \begin{tabular}[t]{@{}r@{}}100,100--\\200,000\end{tabular} &
  stored (0.212~\AA) & $(Z, \Zval)$, 2--3 & no &
  \begin{tabular}[t]{@{}r@{}}8,051,265--\\8,051,425\end{tabular} \\
FERNO-Uni & 240,821 & 30 & 2,408,220\tn{a} & as in the three single-set models & $(Z, \Zval)$, 105 & yes\tn{c} &
  8,084,545 \\
\bottomrule
\end{tabularx}

\vspace{3pt}
\raggedright\textsuperscript{a}An epoch is run in three parts of rounded-up length, which adds 30 (MP-Full) and 10 (FERNO-Uni) updates in total.
\textsuperscript{b}The 119 rows by atomic number and six rows for the second number of valence electrons of Be, Ni, Cu,
Eu, W and Re; the set contains 100 species.
\textsuperscript{c}Zero outside the MP-Full structures.\\
The models of Table~2 of the main text ($C = 64$, $\Nb = 8$) are trained as stated in the Methods.

\vspace{8pt}
\centering
\textbf{c}\hfill\mbox{}\\[2pt]
\begin{tabular}{@{}lrrr@{}}
\toprule
Training structures $n$ & Epochs & Learning rate, from scratch & Learning rate, fine-tuning \\
\midrule
$n < 100$ & 300 & 0.01 & 0.001 \\
$100 \le n \le 2{,}000$ & 100 & 0.01 & 0.01 \\
$n > 2{,}000$ & 50 & 0.01 & 0.01 \\
\bottomrule
\end{tabular}

\end{table}

\begin{table}[t!]
\caption{\textbf{Model size.} Nine models with $C = 32, 64, 96$ and $\Nb = 4, 8, 12$, trained on MP-Mixed with
the settings of FERNO (\stab{st:train}; 50 epochs, $h = 0.1$~\AA, $\Ueff$ input); the last row is FERNO. Parameters include the species
table. NMAE on the MP-Mixed test set; inference time per structure on one H200 GPU, mean over the test set
(Methods). The nine times are from one timing run; those of a separate run (Fig.~1e, Extended Data Fig.~1) differ by up to 6~ms.}
\label{st:size}
\centering
\small
\begin{tabular}{@{}rrrrr@{}}
\toprule
$C$ & $\Nb$ & Parameters & Test NMAE (\%) & Inference time (ms) \\
\midrule
32 & 4  &   343,233 & 0.484 & 31 \\
32 & 8  &   647,745 & 0.402 & 31 \\
32 & 12 &   952,257 & 0.376 & 38 \\
\addlinespace
64 & 4  & 1,238,209 & 0.422 & 29 \\
64 & 8  & 2,437,057 & 0.355 & 40 \\
64 & 12 & 3,635,905 & 0.332 & 49 \\
\addlinespace
96 & 4  & 2,723,009 & 0.394 & 35 \\
96 & 8  & 5,406,017 & 0.333 & 48 \\
96 & 12 & 8,089,025 & 0.319 & 65 \\
\bottomrule
\end{tabular}

\vspace{3pt}
\raggedright The full model of Table~2 of the main text ($C = 64$, $\Nb = 8$) has an NMAE of 0.366\pct, not 0.355\pct,
because its training settings differ ($h = 0.15$~\AA, bfloat16 mixed precision, no $\Ueff$ input; Methods).

\end{table}

\begin{table}[t!]
\caption{\textbf{Error of the resampling against the grid spacing.} NMAE (\%) of the DFT density after
resampling to spacing $h$ and back (\snote{3}): mean over the test set, maximum in parentheses. Bold: the spacing
used for these five sets.}
\label{st:resample}
\centering
\footnotesize
\setlength{\tabcolsep}{3.5pt}
\begin{tabular}{@{}lccccc@{}}
\toprule
$h$ (\AA) & MP-Mixed & MP-Full & Cubic & QMOF & ECD-HSE06 \\
\midrule
0.08 & 0.0040 (0.013) & 0.0040 (0.014) & 0.0040 (0.013) & 0.0027 (0.005) & 0.0026 (0.022) \\
\textbf{0.1} & \textbf{0.0094 (0.033)} & \textbf{0.0092 (0.032)} & \textbf{0.0085 (0.031)} &
  \textbf{0.0063 (0.012)} & \textbf{0.0062 (0.059)} \\
0.12 & 0.0187 (0.063) & 0.0183 (0.064) & 0.0165 (0.060) & 0.0126 (0.025) & 0.0125 (0.117) \\
0.15 & 0.0435 (0.153) & 0.0427 (0.164) & 0.0381 (0.159) & 0.0300 (0.058) & 0.0290 (0.299) \\
0.2 & 0.1468 (0.496) & 0.1445 (0.509) & 0.1197 (0.490) & 0.1280 (0.226) & 0.0944 (1.147) \\
\midrule
Test structures & 1,050 & 1,993 & 986 & 2,000 & 1,000 \\
Stored spacing, median (\AA) & 0.066 & 0.066 & 0.066 & 0.067 & 0.066 \\
Stored points / points at 0.1~\AA, median & 3.5 & 3.5 & 3.4 & 3.5 & 3.5 \\
\bottomrule
\end{tabular}
\end{table}

\begin{table}[t!]
\caption{\textbf{Values of the $\Ueff$ input.} $\Ueff$ (eV) of the reference calculations, by element. The input
is zero for every other element and for every structure computed without $+U$.}
\label{st:ueff}
\centering
\small
\begin{tabularx}{\textwidth}{@{}>{\raggedright\arraybackslash}p{26mm}>{\raggedright\arraybackslash}p{42mm}%
>{\raggedright\arraybackslash}X@{}}
\toprule
Sets & Structures with $+U$ & $\Ueff$ (eV) \\
\midrule
MP-Mixed, MP-Full (also in FERNO-Uni) & the structures that the Materials Project computes with PBE+$U$ (oxides and fluorides of the
  listed metals) &
  V~3.25, Cr~3.7, Mn~3.9, Fe~5.3, Co~3.32, Ni~6.2, Mo~4.38, W~6.2 \\
\addlinespace
ECD-HSE06 & every structure that contains a listed element (assumed for all files: \snote{2}) &
  Ti~4.4, V~2.7, Cr~3.5, Mn~4.0, Fe~4.6, Co~5.0, Ni~5.1, Cu~4.0, Zn~7.5, Ga~3.9, Nb~2.1, Mo~2.4, Tc~2.7, Ru~3.0,
  Rh~3.3, Pd~3.6, Cd~2.1, In~1.9, Ta~2.0, W~2.2, Re~2.4, Os~2.6, Ir~2.8, Pt~3.0, La~7.5, Ce~6.3, Pr~5.5, Nd~6.2,
  Sm~6.4, Eu~5.4, Gd~6.0, Tm~6.0, Yb~6.3, Lu~3.8 \\
\bottomrule
\end{tabularx}

\vspace{3pt}
\raggedright\footnotesize Sources: the public input set of the Materials Project in
pymatgen\cite{ong2013pymatgen}; the public workflow configuration of the ECD database\cite{chen2025ecd}.

\end{table}

\begin{table}[t!]
\caption{\textbf{Architecture.} Hyperparameters of FERNO and of the smaller model of Fig.~1b and Table~2 of the
main text. The species table contains the coefficients of the radial profiles of the atom field (Methods); its number of rows depends on
the training set (\stab{st:train}).}
\label{st:arch}
\centering
\small
\begin{tabularx}{\textwidth}{@{}>{\raggedright\arraybackslash}X>{\raggedright\arraybackslash}p{50mm}%
>{\raggedright\arraybackslash}p{32mm}@{}}
\toprule
 & FERNO & Smaller model \\
\midrule
Channels $C$ & 96 & 64 \\
Reciprocal residual blocks $\Nb$ & 12 & 8 \\
Hidden width of the MLP of a block ($4C$) & 384 & 256 \\
Reciprocal-space kernel & $J = 64$ Gaussians in $|\vG|^2$, $\kmax^2 = 136.5$~\AA$^{-2}$ (520~eV) & same \\
Atom field & $\CU = 16$ channels, $\rc = 2.0$~\AA, $\kU = 16$~\AA$^{-1}$, $\Nr = 10$ radial functions &
  same \\
Input $\vF$, read by the lift and by the MLP of every block & $\rz$ and the 16 channels of the atom field & same \\
Norm & root mean square over the channels of a grid point, learned gain per channel; before the kernel, before
  the MLP and before the head & same \\
Head & scale $\lambda = 0.01$~\eA; mask $m$ falls from 1 to 0 between 3.4 and 4.0~\AA{} from an atom & same \\
Activation & GELU & same \\
Initial values & kernel weights uniform on $[0, 1/C^2]$; lift, MLP matrices and biases: the default of PyTorch
  for linear layers; gains 1; species tables, the columns of the MLP that read the atom field and $\rz$, and the
  head: 0 & same \\
\midrule
Parameters without the species table & 8,050,945 & 2,398,977 \\
Species table & 160 per row; 320 with the $\Ueff$ input & same \\
Parameters of the MP-Mixed model & 8,089,025 (with the $\Ueff$ input) & 2,418,017 (without) \\
\bottomrule
\end{tabularx}

\vspace{3pt}
\raggedright\footnotesize The FNO-style kernel of Table~2 of the main text uses one fixed length,
$L_0 = 6.57$~\AA{} (Methods), the median of the cube root of the cell volume over a subset of about 2,000 MP-Mixed training structures.
\end{table}

\begin{table}[p]
\caption{\textbf{Published test errors.} Test NMAE (\%) as reported in the cited papers (survey of November
2026); ``--'': no value found. \textbf{a}, QM9, EC, NMC and the crystal benchmarks. \textbf{b}, The six MD
molecules; one model per molecule. The models are grouped by how they produce the density (\snote{5}). FERNO: on
the test structures of this work (\snote{2}). Last row: the initial density (\snote{4}). Bold: the lowest
value of a column; underlined: the lowest published value.}
\label{st:published}
\footnotesize
\setlength{\tabcolsep}{3pt}
\renewcommand{\arraystretch}{0.9}
\textbf{a}\par\vspace{2pt}
\begin{tabular*}{\linewidth}{@{\extracolsep{\fill}}lclllllll@{}}
\toprule
Model & Ref. & QM9 & EC & NMC & MP-Full & MP-Mixed & Cubic & ECD-HSE06 \\
\midrule
Superposition of atomic densities of the DFT code & \citenum{jorgensen2022equivariant} & 15 & 13 & 7.1 & -- & -- & -- & -- \\
\midrule
\multicolumn{9}{@{}l}{\emph{Probe models}} \\
DeepDFT &  \citenum{jorgensen2020deepdft} & 0.36 & 0.53 & 0.09 & 0.859\tn{a} & 11.50\tn{a} & 14.08\tn{a} & -- \\
DeepDFT2 & \citenum{jorgensen2022equivariant} & 0.27 & \underline{0.18} & \underline{0.06} & 0.799\tn{a} & 15.11\tn{a} & 10.37\tn{a} & -- \\
EGNN & \citenum{cheng2023infgcn} & -- & -- & -- & -- & -- & 11.74\tn{a} & -- \\
DimeNet & \citenum{cheng2023infgcn} & -- & -- & -- & -- & -- & 12.51\tn{a} & -- \\
DimeNet++ & \citenum{cheng2023infgcn} & -- & -- & -- & -- & -- & 12.18\tn{a} & -- \\
ChargE3Net & \citenum{koker2024charge3net} & 0.196 & -- & \underline{0.060} & 0.523 & -- & -- & 1.534\tn{a} \\
DPA3 with virtual atoms & \citenum{dpa3density2026} & 0.180\tn{b} & -- & \underline{0.060} & \underline{0.436}\tn{b} & -- & -- & -- \\
\addlinespace[3pt]
\multicolumn{9}{@{}l}{\emph{Basis models}} \\
InfGCN &  \citenum{cheng2023infgcn} & 0.869\tn{c} & -- & -- & -- & 5.35\tn{a,d} & 8.98\tn{d} & -- \\
InfGCN (PaddleMaterials) & \citenum{paddlematerials2026} & -- & -- & -- & -- & -- & 7.78\tn{d} & -- \\
SCDP & \citenum{fu2024scdp} & 0.178 & -- & -- & -- & -- & 2.59\tn{b} & -- \\
E3STO & \citenum{e3sto2024} & --\tn{e} & -- & -- & -- & -- & 5.10 & -- \\
ELECTRA & \citenum{elsborg2025electra} & 0.176 & -- & -- & -- & -- & -- & -- \\
BOA & \citenum{boa2026} & \underline{0.134} & -- & -- & -- & -- & -- & -- \\
ELECTRAFI\tn{f} & \citenum{elsborg2026electrafi} & -- & -- & -- & 0.58\tn{g} & \underline{1.24} & \underline{1.37} & \underline{1.35} \\
PE-EDP & \citenum{peedp2026} & 0.31\tn{h} & -- & -- & -- & -- & 2.72\tn{h} & -- \\
OrbFlow & \citenum{orbflow2026} & 0.152 & -- & -- & -- & -- & -- & -- \\
\addlinespace[3pt]
\multicolumn{9}{@{}l}{\emph{Neural operators}} \\
GNO & \citenum{cheng2023infgcn} & -- & -- & -- & -- & -- & 53.55\tn{a} & -- \\
FNO & \citenum{cheng2023infgcn} & -- & -- & -- & -- & -- & 48.08\tn{a} & -- \\
LNO & \citenum{cheng2023infgcn} & -- & -- & -- & -- & -- & 46.33\tn{a} & -- \\
GPWNO\tn{d} & \citenum{kim2024gpwno} & --\tn{e} & -- & -- & -- & 4.84 & 7.69 & -- \\
FERNO (this work) & & \textbf{0.049} & \textbf{0.029} & \textbf{0.033} & \textbf{0.242} & \textbf{0.319} & \textbf{0.291} & \textbf{0.524} \\
\midrule
Initial density $\rz$ (this work) & & 9.21 & 8.66 & 3.30 & 3.91 & 3.74 & 2.61 & 3.75 \\
\bottomrule
\end{tabular*}

\vspace{8pt}
\textbf{b}\par\vspace{2pt}
\begin{tabular*}{\linewidth}{@{\extracolsep{\fill}}lcllllll@{}}
\toprule
Model & Ref. & Ethanol & Benzene & Phenol & Resorcinol & Ethane & Malonaldehyde \\
\midrule
\multicolumn{8}{@{}l}{\emph{Probe models}} \\
DeepDFT\tn{a} & \citenum{jorgensen2020deepdft} & 7.34 & 6.61 & 9.09 & 8.18 & 8.31 & 9.31 \\
DeepDFT2\tn{a} & \citenum{jorgensen2022equivariant} & 8.83 & 5.49 & 7.00 & 6.95 & 6.36 & 10.68 \\
\addlinespace[3pt]
\multicolumn{8}{@{}l}{\emph{Basis models}} \\
InfGCN\tn{d,i} & \citenum{cheng2023infgcn} & 8.43 & 5.11 & 5.51 & 5.95 & 7.01 & 10.34 \\
SCDP & \citenum{fu2024scdp} & 2.34 & 1.13 & 1.29 & 1.35 & 2.05 & 2.71 \\
E3STO & \citenum{e3sto2024} & 1.47 & 0.78 & 0.70 & 0.76 & 1.45 & 1.49 \\
ELECTRA & \citenum{elsborg2025electra} & 1.02 & 0.45 & \underline{0.56} & 0.62 & 0.91 & 0.80 \\
BOA & \citenum{boa2026} & \underline{0.710} & \underline{0.361} & \underline{0.56} & \underline{0.371} & \underline{0.772} & \underline{0.61} \\
PE-EDP & \citenum{peedp2026} & 1.87 & 1.02 & 1.41 & 1.44 & 1.40 & 2.42 \\
OrbFlow & \citenum{orbflow2026} & 1.078 & 0.421 & 0.575 & 0.663 & 0.871 & 1.177 \\
\addlinespace[3pt]
\multicolumn{8}{@{}l}{\emph{Neural operators}} \\
GPWNO\tn{d} & \citenum{kim2024gpwno} & 4.00 & 2.45 & 2.68 & 2.73 & 3.67 & 5.32 \\
FERNO (this work) & & \textbf{0.104} & \textbf{0.044} & \textbf{0.062} & \textbf{0.071} & \textbf{0.081} & \textbf{0.212} \\
\midrule
Initial density $\rz$ (this work) & & 10.25 & 10.13 & 9.98 & 9.87 & 9.34 & 9.49 \\
\bottomrule
\end{tabular*}

\vspace{3pt}
{\raggedright\scriptsize
\textsuperscript{a}Trained by the authors of another paper: those of ChargE3Net (MP-Full), GPWNO (MP-Mixed),
InfGCN (Cubic, MD molecules) and the ECD database (ECD-HSE06, from scratch).
\textsuperscript{b}Not stated to be on the full grid.
\textsuperscript{c}The released model, scored by the authors of SCDP (\snote{5}).
\textsuperscript{d}Grid points with a positive DFT density only.
\textsuperscript{e}Reported only on the last 1,600 test molecules.
\textsuperscript{f}The model is given the electron number of the DFT density at test time.
\textsuperscript{g}On ELECTRAFI's own split of the same data.
\textsuperscript{h}The split is not available to us.
\textsuperscript{i}Seven further models of the same paper have higher errors (11 to 85\pct) and are not listed.
\par}
\end{table}

\FloatBarrier
\clearpage
\phantomsection\label{sec:sref}
\bibliographystyle{naturemag}
\bibliography{references}